\documentclass[aps,superscriptaddress,eqsecnum,nofootinbib,showpacs,preprintnumbers]{revtex4-2}
\usepackage[utf8]{inputenc}
\usepackage{amsmath}
\usepackage{amssymb}
\usepackage{amsfonts,amsthm,bm}
\usepackage{color,xcolor}
\usepackage{comment}
\usepackage{soul}

\usepackage{graphicx,epsfig}
\usepackage{float}
\usepackage{subcaption}
\usepackage{tikz}
\newcommand{\be}{\begin{eqnarray}}
	\newcommand{\ee}{\end{eqnarray}}
\newcommand{\bea}{\begin{eqnarray}}
	
	\newcommand{\eea}{\end{eqnarray}}

\usepackage[normalem]{ulem} 

\definecolor{azure(colorwheel)}{rgb}{0.0, 0.5, 1.0}
\definecolor{DarkViolet}{RGB}{148,0,211}
\definecolor{myDarkBlue}{rgb}{0,0.1,0.7}
\definecolor{DarkBlue}{RGB}{0,0,153}
\definecolor{amber}{rgb}{1.0, 0.49, 0.0}
\definecolor{amaranth}{rgb}{0.9, 0.17, 0.31}
\definecolor{nicered}{rgb}{0.7,0.1,0.1}
\definecolor{brown}{rgb}{0.5,0.1,0.1}
\definecolor{nicegreen}{rgb}{0.0,0.3,0.0}
\definecolor{tealgreen}{rgb}{0.0, 0.51, 0.5}

\definecolor{tclr}{RGB}{148,0,211}

\usepackage{hyperref}
\hypersetup{colorlinks,bookmarksopen,
	bookmarksnumbered,
	citecolor={nicered},
	linkcolor={myDarkBlue},
	urlcolor={tealgreen},
	pdfstartview=FitH}

\newcommand{\beq}{\begin{equation}}
\newcommand{\eeq}{\end{equation}}
\newcommand{\bseq}{\begin{subequations}}
	\newcommand{\eseq}{\end{subequations}}

\usepackage{times}

\graphicspath{{Figs/}}

\usepackage{orcidlink}
\def\idkara{\orcidlink{0000-0002-5479-6513}}
\def\idbako{\orcidlink{0000-0002-3012-6144}}

\makeatletter
\DeclareRobustCommand{\HideAppendixSubsections}{\let\l@subsection\@gobbletwo}
\makeatother

\begin{document}
\title{A unified framework for regular black holes and their thermodynamics}
\author{Athanasios Bakopoulos\idbako}
\email{atbakopoulos@gmail.com}
\affiliation{Departamento de F\'{i}sica Te\'{o}rica, Facultad de Ciencias F\'{i}sicas, Universidad Complutense de Madrid, 28040 Madrid, Spain}
\author{Thanasis Karakasis\idkara}
\email{thanasiskarakasis@mail.ntua.gr}
\affiliation{Physics Department, School of Applied mathematical and Physical Sciences, National Technical University of Athens, 15780 Zografou Campus, Athens, Greece.}
\begin{abstract}
\noindent\textbf{Abstract.} In this work, we investigate the construction and thermodynamics of regular black holes in the framework of shift and parity symmetric beyond Horndeski gravity. Starting from a family of black holes featuring primary scalar hair, we regularize the spacetime by appropriately relating the scalar parameter to the ADM mass of the black hole. As a result, the scalar hair becomes secondary, while the mass remains a free parameter of the solution. For particular choices of the action functionals, we recover the Bardeen, Dymnikova and Lorentzian-smeared Schwarzschild geometries, as well as a subclass of the Zhao density profiles. The Gaussian-smeared Schwarzschild geometry is also recovered in an appropriate limit. Utilizing Euclidean methods, we show that, although the scalar hair is secondary, the scalar field contributes nontrivially to the boundary terms of the action, resulting in a thermodynamic energy different from the ADM mass of the black hole. The entropy respects Bekenstein’s area law, while the temperature is determined entirely by the spacetime geometry. Finally, we examine the thermal stability of these black holes and show that their temperature exhibits a single maximum for all the configurations examined.
\end{abstract}
\maketitle
\begingroup
\makeatletter
\def\l@f@section{\addpenalty{\@secpenalty}\addvspace{0.35em}}
\tableofcontents
\makeatother
\endgroup
\clearpage
\flushbottom

\section{Introduction}\label{sec:introduction}

Over the past century, General Relativity (GR) has provided a remarkably successful description of gravitational phenomena. Among the most intriguing predictions of the theory is the existence of black holes, objects whose gravitational field is sufficiently strong that a region of spacetime is causally disconnected from distant observers. Despite the success of GR in describing the exterior geometry of these objects, a fundamental difficulty arises when one attempts to extend their spacetime towards the interior. Under rather general assumptions, the singularity theorems establish the existence of incomplete causal geodesics in gravitational collapse \cite{Penrose:1965,HawkingPenrose:1970}. In particular, the well-known Schwarzschild and Kerr solutions exhibit curvature singularities in their interior, where the classical description of gravity ceases to be applicable. The question then naturally arises as to whether a modification of the gravitational dynamics in the strong-field regime may allow for the existence of black holes whose spacetime remains regular.

The first example of a regular black-hole geometry was proposed by Bardeen \cite{Bardeen}, and subsequently different realizations of nonsingular spacetimes were introduced by Dymnikova and Hayward \cite{Dymnikova:1992ux,Hayward:2005gi}. In a static and spherically symmetric configuration, a particularly interesting possibility consists in replacing the central singularity by a region in which the geometry approaches that of de Sitter spacetime. The resulting configuration may retain the usual Schwarzschild asymptotics while possessing a substantially different internal structure. Depending on the parameters of the solution, such a geometry may describe either a black hole or a regular horizonless object. A considerable amount of work has been devoted to the properties of these configurations (for a review, see Ref.~\cite{Lan:2023cvz}). It should be stressed, however, that the regularity of the static geometry is only one of the conditions that a physically viable black hole should satisfy. The behavior of perturbations in the vicinity of the inner horizon, in particular, has raised important questions concerning the dynamical viability of regular black holes \cite{CarballoRubio:2021inner,CarballoRubio:2022inner}.

An important aspect of the aforementioned geometries concerns the nature of the theory that supports them. In GR, several regular black-hole solutions have been obtained by coupling gravity to nonlinear electrodynamics \cite{AyonBeato:1998regular,Ayon-Beato:2000mjt,Dymnikova:2004electric,FanWang:2016regular}. In fact, the Bardeen geometry, originally introduced at the level of the metric, was subsequently realized as a solution of the Einstein equations in the presence of a nonlinear magnetic monopole \cite{Ayon-Beato:2000mjt}. A rather different approach has been to start from a smeared matter distribution, motivated by arguments originating in noncommutative geometry \cite{Nicolini:2005vd,Lorentzian:2022}. Interestingly, even density profiles employed in the description of dark matter halos can, under suitable assumptions on the associated stress-energy tensor, give rise to regular black-hole geometries \cite{Batic:2022zhao,Konoplya:2025dm}. More recently, regular black holes have been constructed within higher-curvature theories of gravity \cite{Bueno:2024dgm} and in theories featuring additional gravitational degrees of freedom \cite{Baake:2021regular,Charmousis:2025proca,Fernandes:2025proca,Bahamonde:2026hedgehog}. Simple scalar field theories have also been shown to host regular geometries interpolating between wormholes and regular black holes \cite{Bronnikov:2005gm,Karakasis:2023hni}, where the scalar field is assumed to be a phantom one. Although the physical motivation behind these constructions may differ considerably, the resulting geometries often exhibit similar properties. It would therefore be of interest to investigate whether a common class of gravitational actions is capable of supporting a number of these geometries, rather than considering each of them as a separate theoretical construction.

Among the various extensions of GR, scalar-tensor (ST) theories provide a particularly suitable framework for addressing such a question. The inclusion of an additional scalar degree of freedom allows for nontrivial interactions between the scalar field and the curvature of spacetime. The most general ST theory in four dimensions featuring a single scalar field and leading to second-order field equations is Horndeski gravity \cite{Horndeski:1974wa}. The subsequent development of beyond Horndeski and degenerate higher-order scalar-tensor theories considerably enlarged the space of admissible scalar-curvature interactions, by allowing higher-order field equations subject to degeneracy conditions that remove the unwanted additional degree of freedom \cite{Gleyzes:2014dya,Langlois:2015cwa,Kobayashi:2019review}. The functional freedom of these theories, although desirable from a theoretical point of view, renders the extraction of explicit local solutions particularly challenging. One way to simplify the problem without eliminating the scalar degree of freedom is to impose additional symmetries at the level of the action.

Of particular interest to us is the shift symmetry of the scalar field, $\Phi\rightarrow\Phi+\mathrm{const.}$, which restricts the action to depend on derivatives of the scalar field and leads to a conserved Noether current. Even in the presence of this symmetry, however, the existence of black holes endowed with scalar hair is not a trivial matter, as illustrated by the no-scalar-hair theorem for Galileon theories \cite{Hui:2012nohair}. A particularly fruitful way to evade some of the assumptions entering such theorems was proposed in Ref.~\cite{Babichev:2013cya}. Since the action is invariant under a constant shift of the scalar field, the latter may assume a linear dependence on the time coordinate, namely $\Phi=qt+\Psi(r)$, while the metric remains static. Initially, this property allowed for the construction of configurations in which a nontrivial scalar field coexists with a geometry familiar from GR. It has since proved instrumental in the construction of genuinely different black-hole solutions.

It is important at this point to distinguish between primary and secondary scalar hair. In the case of secondary scalar hair, although the scalar field is nontrivial and may modify the geometry, its contribution does not introduce an independent physical parameter of the black-hole solution. On the other hand, a black hole endowed with primary scalar hair is characterized by an additional charge independent of its mass and of the other usual black-hole charges. Within the shift-symmetric framework of interest here, this charge is associated with the Noether current of the scalar sector, and the parameter $q$ controlling the time dependence of the scalar field is independent of the ADM mass $M$. The existence of such configurations in shift-symmetric beyond Horndeski gravity was established in Refs.~\cite{Bakopoulos:2023fmv,Baake:2023zsq,Bakopoulos:2023sdm}. The presence of primary scalar hair thus extends not only the spectrum of black-hole solutions, but also the freedom available in constructing a regular geometry. Further developments concerning the space of theories, the perturbations of these solutions and the extension to nonhomogeneous geometries can be found in Refs.~\cite{Bakopoulos:2025filters,Charmousis:2025axial,Bahamonde:2026nonreciprocal}.

In Ref.~\cite{Bakopoulos:2023sdm}, we made use of this freedom to construct a large family of exact, static and spherically symmetric solutions within a subclass of shift and parity symmetric beyond Horndeski gravity. An interesting property of these solutions is that the contribution of the primary scalar hair to the metric can be employed to remove the central curvature singularity. This is achieved by imposing a relation between $q$ and $M$, upon which the scalar hair becomes secondary. There is, however, a particularly important distinction between fixing the scalar parameter in terms of the mass and fixing the mass through the parameters of the theory. In our case, the former procedure allows the mass to remain an independent parameter of the regular solution, while all coupling constants of the action are held fixed. This is a desirable property if one wishes to study the thermodynamics of the regular configurations, since a variation of the mass need not entail a variation of the underlying gravitational theory.

A further motivation for our analysis stems from the nontrivial nature of regular black-hole thermodynamics. Ever since the identification of black-hole entropy and Hawking radiation \cite{Bekenstein:1973,Hawking:1975}, the thermodynamic description of black holes has provided a valuable connection between gravitation and quantum theory. In the case of regular black holes, however, it has been observed that the differential of the ADM mass along a regular family need not coincide with the product of the geometric Hawking temperature and the variation of the horizon area divided by four. This apparent discrepancy has been approached in different ways, depending on the underlying theory and the choice of thermodynamic variables \cite{Ma:2014firstlaw,Murk:2023firstlaw,Simovic:2023thermo,Toshmatov:2026firstlaw}. A particularly interesting development in this direction was presented in Ref.~\cite{Bueno:2024dgm}, where regular black holes arising in purely gravitational theories were shown to admit a consistent and universal thermodynamic description without requiring a modification of the standard first law involving the ADM mass. It is therefore particularly relevant to derive the thermodynamic quantities from the action of the theory that supports the regular geometry, instead of assuming beforehand which energy enters the first law.

The presence of a linearly time-dependent scalar field renders this task rather involved. Although the corresponding spacetime is static, the scalar sector cannot simply be treated as time independent in the variation of the action. In a previous work \cite{Bakopoulos:2024ogt}, we developed a Euclidean approach to the thermodynamics of black holes featuring primary scalar hair. Within the same scalar-tensor framework, the Bardeen solution has also been studied in Ref.~\cite{Myung:2025smarr} by means of an extended thermodynamic description. Here we pursue a complementary line of investigation. In particular, we keep the parameters of the theory fixed and account for the fact that the variations of the mass and the scalar parameter are no longer independent once regularity is imposed. Employing the Euclidean approach \cite{Gibbons:1976ue, Bakopoulos:2024hah, Bakopoulos:2024zke, Bakopoulos:2025eps}, we evaluate the boundary terms of the action and derive the first law of thermodynamics for the regular solutions.

In the present work we are primarily interested in two aspects of the regular family. First, we show that a large number of regular geometries previously constructed in different theoretical frameworks are naturally contained in the solution space of the above scalar-tensor theories. Although the construction admits a much more general class of action functionals, for simplicity we focus on the subclass for which the regularity condition can be explicitly solved for $q$ in terms of $M$ (up to the choice of sign of the scalar parameter). Besides recovering the Bardeen \cite{Bardeen,Ayon-Beato:2000mjt}, Dymnikova \cite{Dymnikova:2004electric} and Lorentzian-smeared Schwarzschild \cite{Lorentzian:2022} geometries, we establish a correspondence with an entire subclass of the Zhao density profiles \cite{Zhao:1996,Batic:2022zhao} and recover the Gaussian-smeared Schwarzschild geometry \cite{Nicolini:2005vd} in an appropriate limit. Second, we develop a common thermodynamic description of this power-law family. The scalar contribution to the boundary variation naturally yields a thermodynamic energy different from the ADM mass, without imposing a modification of the first law by hand. Finally, we examine the thermal properties of the family in its generality, paying particular attention to the dependence on the power-law exponent and the qualitatively distinct asymptotic behaviors of the two energies.

The article is organized as follows. In Sec.~\ref{sec:theory} we briefly review the theoretical framework and the solutions featuring primary scalar hair. In Sec.~\ref{sec:regular} we construct the regular family and establish its correspondence with known geometries. Section~\ref{sec:thermo} is devoted to the Euclidean derivation of the thermodynamic quantities. In Sec.~\ref{sec:properties} we study the thermal behavior and the relation between the ADM mass and the reduced thermodynamic energy. We present our conclusions in Sec.~\ref{sec:conclusions}. Further technical details are provided in the appendices.

\section{Theoretical framework}\label{sec:theory}

We start our analysis with the general shift and parity symmetric beyond Horndeski theory \cite{Horndeski:1974wa,Gleyzes:2014dya}, whose action functional, in geometrized units ($c=G=1$), reads
\begin{equation}
\mathcal{S}=\int \frac{d^4x\sqrt{|g|}}{16\pi}\left[G_4(X)R+G_{4X}(X)\left[(\square\Phi)^2-\Phi_{;\mu\nu}\Phi^{;\mu\nu}\right]+G_2(X)+F_4(X)\epsilon^{\mu\nu\rho\sigma}\epsilon^{\alpha\beta\gamma}{}_{\sigma}\Phi_{;\mu}\Phi_{;\alpha}\Phi_{;\nu\beta}\Phi_{;\rho\gamma}\right],
\label{eq:action}
\end{equation}
where $X=-\partial_\mu\Phi\partial^\mu\Phi/2$ is the kinetic term of the scalar field and the subscript $X$ denotes differentiation with respect to it. Throughout this work we will be occupied with static and spherically symmetric spacetimes that are homogeneous in the sense that $g_{tt}g_{rr}=-1$, and thus employ the following metric and scalar field ans\"atze:
\begin{equation}
 ds^2=-h(r)dt^2+\frac{dr^2}{h(r)}+r^2d\Omega^2,\qquad
 \Phi(t,r)=\chi(t)+\Psi(r),\qquad \chi(t)=qt.\label{eq:ansatz}
\end{equation}
The linear time dependence of the scalar field is permitted by the internal shift symmetry of the action, while the staticity of the metric remains unaffected. Associated with this symmetry is the conserved Noether current $J^\mu$, which satisfies $\nabla_\mu J^\mu=0$. As shown in \cite{Bakopoulos:2023sdm}, the scalar parameter $q$ is related to the charge emanating from this current, $Q_s=\mathcal{N}^{-1}\int\star J$, with $\mathcal{N}$ a normalization constant. When $q$ can be specified independently of the ADM mass, the scalar hair of the solution is primary. This property will be of particular importance for the regularization of the geometries considered here.

Following the construction of \cite{Bakopoulos:2023sdm}, we consider the subclass of theories which admits homogeneous solutions and for which the action functionals $G_2(X)$ and $G_4(X)$ are linearly dependent. More specifically, we assume the following form for the three functionals of the theory, which is compatible with the condition $g_{tt}g_{rr}=-1$:
\begin{equation}
 G_2(X)=\frac{2b}{\lambda^2}S(X),\qquad G_4(X)=1+bS(X),\qquad F_4(X)=\frac{b}{4X^2}\left[S(X)-2XS_X(X)\right],\label{eq:functions}
\end{equation}
where $b$ and $\lambda$ are coupling constants, with $\lambda>0$. The information regarding the particular theory is now encoded in the function $S(X)$, which we require to vanish in the limit $X\rightarrow0$ so as to recover the general relativistic vacuum in the absence of the scalar field. Within this subclass the independent field equations of \cite{Bakopoulos:2023sdm} assume the rather simple form
\begin{equation}
 S_X\left(1+\frac{r^2}{\lambda^2}-\frac{q^2}{2X}\right)=0,\qquad
 (rh)'=1+\frac{2br^2}{\lambda^2}\left(2XS_X-S\right),\label{eq:field}
\end{equation}
where a prime denotes differentiation with respect to the radial coordinate. The former equation is algebraic in $X$, while the latter is of first order in the metric function. Hence, on the branch $S_X\ne0$,
\begin{equation}
 X(r)=\frac{q^2}{2}\frac{1}{1+r^2/\lambda^2},\qquad
 \Psi'=\pm\frac{q}{h}\sqrt{1-\frac{h}{1+r^2/\lambda^2}}.\label{eq:X}
\end{equation}
The last expression follows from the definition of $X$. By virtue of the parity symmetry we may restrict ourselves to $q\geq0$. The sign of the radial part can be chosen so that the scalar is regular at the future horizon in ingoing coordinates.

Although the system is integrable for an arbitrary $S(X)$, it is convenient to consider the power-series representation adopted in \cite{Bakopoulos:2023sdm,Bakopoulos:2024ogt},
\begin{equation}
 S(X)=\sum_n c_n X^n,\qquad n>\frac32,\label{eq:series}
\end{equation}
where, for simplicity, we denote the power of $X$ directly by $n$ (rather than $n/s$ as in the aforementioned works). The restriction on the powers ensures that each contribution to the ADM mass and the scalar charge is finite. We assume convergence whenever an infinite series is considered. Direct integration of Eq.~\eqref{eq:field}, with the integration constant fixed in terms of the ADM mass $M$, yields
\begin{equation}
 h(r)=1-\frac{2M}{r}+\frac{b}{2r}\sum_n(2n-1)c_n\left(\frac{q^2}{2}\right)^n
 \left[\frac{4r^3}{3\lambda^2}{}_2F_1\left(\frac32,n;\frac52;-\frac{r^2}{\lambda^2}\right)-\sqrt{\pi}\lambda\frac{\Gamma(n-3/2)}{\Gamma(n)}\right].\label{eq:generalmetric}
\end{equation}
The asymptotic expansion of the metric function reveals that the contribution of the scalar field falls off faster than $1/r$, allowing us to identify $M$ with the ADM mass of the configuration. The scalar parameter $q$, on the other hand, is associated with the conserved charge of the shift symmetry. In particular, employing the Noether current evaluated in \cite{Bakopoulos:2023sdm}, one obtains (with the overall orientation and normalization absorbed in $\mathcal{N}$)
\begin{equation}
 Q_s=\frac{8\pi^{3/2}b\lambda}{\mathcal{N}q}\sum_n n c_n\left(\frac{q^2}{2}\right)^n\frac{\Gamma(n-3/2)}{\Gamma(n)},\qquad n>\frac32.\label{eq:scalarQ}
\end{equation}
Thus, for a given choice of the functionals of the theory, the above solutions are characterized by the two independent parameters $M$ and $q$. As we will see below, the freedom associated with the latter is precisely what enables us to regularize these geometries.

The construction of Ref.~\cite{Bakopoulos:2023sdm} has recently been extended by Bahamonde, Nakas and Iteanu \cite{Bahamonde:2026nonreciprocal} to static geometries with two independent metric functions, without imposing the condition\footnote{Homogeneous and nonhomogeneous solutions are referred to as reciprocal and nonreciprocal solutions, respectively, in Ref.~\cite{Bahamonde:2026nonreciprocal}.} $g_{tt}g_{rr}=-1$. In particular, their analysis yields families of nonhomogeneous black holes with primary scalar hair that can also be regularized by relating the scalar parameter to the mass. These results open up the possibility of further correspondences with known regular geometries and of extending the thermodynamic analysis to nonhomogeneous configurations. Here we restrict our study to the homogeneous family described above.

\section{Regular black-hole solutions}\label{sec:regular}

Let us now examine under which conditions the black-hole solutions of Eq.~\eqref{eq:generalmetric} can be rendered regular. Expanding the metric function in the vicinity of the origin, one can see that the only divergent term is proportional to \(1/r\). In order to eliminate this term, the following relation between the ADM mass and the scalar parameter has to hold
\begin{equation}
 M=-\frac{\sqrt{\pi}b\lambda}{4}\sum_n (2n-1)c_n\left(\frac{q^2}{2}\right)^n\frac{\Gamma(n-3/2)}{\Gamma(n)}.\label{eq:generalregularity}
\end{equation}
In this case $h(r)=1+\mathcal{O}(r^2)$, with an expansion in even powers of $r$ in a neighborhood of the origin. Consequently, the curvature invariants remain finite there. An important consequence of Eq.~\eqref{eq:generalregularity} is that the scalar hair is no longer primary: the regular configurations constitute a one-parameter family of solutions.

As Eq.~\eqref{eq:generalregularity} stands, one can always eliminate $M$ from the solution in favor of $q$. Alternatively, one can regard the ADM mass as the independent parameter of the regular family, provided that the above relation is invertible on the branch under consideration. For an arbitrary $S(X)$, however, such an inversion cannot in general be performed analytically. Since in the present work we aim to investigate the thermodynamics of regular black holes in terms of their mass, we will consider the power-law subclass $S(X)=X^n$. In doing so, we retain a family of distinct theories described by $n$, while the regularity condition can be explicitly solved for $q^{2n}$. A discussion of the corresponding parametrization in the case of a generic $S(X)$ is given in Appendix~\ref{app:series}.

In the power-law subclass the action functionals assume the form
\begin{equation}
 G_2(X)=\frac{2b}{\lambda^2}X^n,\qquad G_4(X)=1+bX^n,\qquad F_4(X)=\frac{b(1-2n)}{4}X^{n-2}.\label{eq:monomial}
\end{equation}
For this subclass we may solve the regularity condition, Eq.~\eqref{eq:generalregularity}, directly for the scalar parameter in terms of the ADM mass, i.e.
\begin{equation}
 q^{2n}=-\frac{2^{n+2}\Gamma(n)}{(2n-1)\sqrt{\pi}b\lambda\Gamma(n-3/2)}M.\label{eq:qM}
\end{equation}
For configurations of positive mass, the above relation requires $b<0$.
Eliminating the parameter $q$ from the metric by means of Eq.~\eqref{eq:qM}, we arrive at the following expression for the regular geometries:
\begin{equation}
 h(r)=1-\frac{8Mr^2\Gamma(n)}{3\sqrt{\pi}\lambda^3\Gamma(n-3/2)}{}_2F_1\left(\frac32,n;\frac52;-\frac{r^2}{\lambda^2}\right).\label{eq:regularmetric}
\end{equation}
The regular nature of these geometries is further illustrated by the expansion of the metric function near the origin,
\begin{equation}
 h(r)=1-\frac{8M\Gamma(n)}{3\sqrt{\pi}\lambda^3\Gamma(n-3/2)}r^2+\mathcal{O}(r^4),\label{eq:core}
\end{equation}
which reveals a de Sitter core for $M>0$. At infinity, on the other hand, $h(r)=1-2M/r+\mathcal{O}(r^{2-2n})$.

The effective energy-momentum tensor defined through $G^\mu{}_{\nu}=8\pi T^\mu{}_{\nu,\mathrm{eff}}$ is characterized by the energy density and pressures
\begin{equation}
 \rho(r)=\frac{M\Gamma(n)}{\pi^{3/2}\lambda^3\Gamma(n-3/2)}\left(1+\frac{r^2}{\lambda^2}\right)^{-n},\qquad p_r=-\rho,\qquad p_t=\rho\left(\frac{nr^2}{r^2+\lambda^2}-1\right).\label{eq:effectiveprofile}
\end{equation}
These expressions will also prove useful when comparing our family with previously studied regular density profiles. Since $b<0$ and $\rho'\leq0$, the weak energy condition is respected by the effective source. 
Depending on the value of the mass, the geometry described by Eq.~\eqref{eq:regularmetric} may correspond to a regular black hole or a horizonless configuration. Indeed, writing $h=1-2m(r)/r$, the function $m(r)/r$ vanishes both at the origin and at infinity, and has a single maximum: the derivative of $rm'-m$ is $rm''$, which changes sign once, from positive to negative, at $r=\lambda/\sqrt{n-1}$. Thus there exist two horizons above a critical value of the mass, a degenerate horizon at the critical value and no horizon below it. In what follows we will focus on the regular black-hole configurations and denote their outer horizon by $r_h$.

\subsection{Regular black holes and dark matter density profiles}\label{sec:darkmatter}

The general expression in Eq.~\eqref{eq:regularmetric} encompasses a number of geometries that have been constructed in different theoretical frameworks. Let us now compare the energy density of Eq. (\ref{eq:effectiveprofile}) with the well-known Zhao density profile \cite{Zhao:1996}. In the language of that construction, one starts from an effective mass function of the form $m(r)=4\pi\int_0^r \rho(\tilde r)\tilde r^2 d\tilde r$ and writes the metric as $h(r)=1-2m(r)/r$. For the class studied here, Eq.~\eqref{eq:effectiveprofile} gives exactly such a profile.

Indeed, the general Zhao profile reads
\begin{equation}
 \rho_{\rm Zhao}(r)=\frac{\rho_0}{(r/r_0)^\gamma[1+(r/r_0)^\alpha]^{(\beta-\gamma)/\alpha}}.\label{eq:zhao}
\end{equation}
The identification
\begin{equation}
 \alpha=2,\qquad \beta=2n,\qquad \gamma=0,\qquad r_0=\lambda,\qquad \rho_0=\rho(0),\label{eq:zhaomap}
\end{equation}
establishes an exact correspondence with the cored, finite-mass subclass of Eq.~\eqref{eq:zhao} with $\alpha=2$. The condition $n>3/2$ translates into $\beta>3$, which is precisely the requirement for the total mass to remain finite. 

Regular black-hole geometries associated with Zhao profiles were studied in \cite{Batic:2022zhao}, where the density profile and the radial equation of state $p_r=-\rho$ were postulated as the source of the Einstein equations. See also \cite{Konoplya:2025dm} for related dark matter inspired constructions. Our family reproduces the same geometric data without introducing an independent dark matter fluid or a phenomenological equation of state at the level of the action. Instead, the density and pressures in Eq.~\eqref{eq:effectiveprofile} emerge as effective quantities of the scalar-tensor solution. The correspondence extends beyond the effective density profile. In Appendix~\ref{app:zhao}, we explicitly demonstrate that the metric function obtained in Ref.~\cite{Batic:2022zhao}, expressed in terms of the incomplete beta function, reduces precisely to Eq.~\eqref{eq:regularmetric} for the parameter choice given in Eq.~\eqref{eq:zhaomap}. 

\subsection{The Dymnikova and Lorentzian-smeared Schwarzschild geometry}\label{sec:lorentzian}

For $n=2$, Eq.~\eqref{eq:regularmetric} becomes elementary and the regularity condition in Eq.~\eqref{eq:qM} yields
\begin{equation}
 h(r)=1-\frac{4M}{\pi r}\left[\arctan\left(\frac r\lambda\right)-\frac{r\lambda}{r^2+\lambda^2}\right],\qquad q^4=-\frac{16M}{3\pi b\lambda}.\label{eq:lorentzianmetric}
\end{equation}
Equivalently, the mass function can be written as
\begin{equation}
 m(r)=\frac{2M}{\pi}\left[\arctan\left(\frac r\lambda\right)-\frac{r\lambda}{r^2+\lambda^2}\right],
\end{equation}
which follows from the density profile $\rho=M\lambda/[\pi^2(r^2+\lambda^2)^2]$. The same geometry was obtained by Dymnikova in nonlinear electrodynamics \cite{Dymnikova:2004electric}. It also coincides with the noncommutative-inspired Schwarzschild geometry associated with a Lorentzian mass distribution \cite{Lorentzian:2022}. In the latter representation the noncommutative parameter $\Theta$ is related to our length scale by $\lambda=\sqrt{\pi\Theta}$. In contrast to constructions based on a prescribed smeared matter source, here the same profile follows directly from the scalar-tensor theory of Eq.~\eqref{eq:monomial} with $n=2$. As we will see in Sec.~\ref{sec:properties}, this particular geometry also marks the borderline case in the asymptotic behavior of the thermodynamic energy difference.

In the nonlinear electrodynamics realization of Dymnikova \cite{Dymnikova:2004electric}, the characteristic length $r_0$ is related to both the electric charge and the coupling parameter of the theory. Consequently, varying the ADM mass while keeping $r_0$ fixed requires a variation of the underlying theory. In our construction, by contrast, the corresponding length scale $\lambda$ is a fixed coupling constant, while the ADM mass remains free to vary along the regular family.

\subsection{The Bardeen geometry}\label{sec:bardeen}

Among the geometries contained in Eq.~\eqref{eq:regularmetric}, the case $n=5/2$ is of particular interest. For this value of the exponent the hypergeometric function appearing in Eq.~\eqref{eq:regularmetric} reduces to $(1+r^2/\lambda^2)^{-3/2}$ and we recover exactly the Bardeen geometry,
\begin{equation}
 h(r)=1-\frac{2Mr^2}{(r^2+\lambda^2)^{3/2}},\qquad q^5=-\frac{3\sqrt{2}}{b\lambda}M.\label{eq:bardeen}
\end{equation}
The extremal configuration corresponds to $r_h=\sqrt{2}\lambda$ and $M=3\sqrt{3}\lambda/4$. Although the above metric is identical to that of the Bardeen black hole, the theory supporting it is fundamentally different. In the nonlinear electrodynamics realization of the Bardeen solution by Ay\'on-Beato and Garc\'ia \cite{Ayon-Beato:2000mjt}, the nonlinear electromagnetic Lagrangian involves the parameter $s=|g|/(2M)$, where $g$ denotes the magnetic charge. Consequently, varying $M$ at fixed $g$ in that representation generally entails a variation of the parameters entering the action itself.

In our case the action is entirely specified by the functionals of Eq.~\eqref{eq:monomial}, with $n=5/2$, and the constants $b$ and $\lambda$. Neither the ADM mass nor the scalar parameter enters the action. It is the existence of the initially independent scalar parameter $q$ that enables us to regularize the geometry while leaving the mass free to vary within a given theory. Once regularity is imposed, $M$ and $q$ are no longer independent, and either can be used to parametrize the regular family. This distinction is particularly important for the thermodynamic analysis that follows, since we will allow the mass to vary while keeping all the coupling constants of the action fixed.

\subsection{Additional regular black-hole geometries}\label{sec:additional}

\begin{table}[t]
\centering
\begin{tabular}{cll}
\hline\hline
$n$ & Regular geometry or density profile & Reference \\
\hline
$2$ & Dymnikova / Lorentzian-smeared Schwarzschild & \cite{Dymnikova:2004electric,Lorentzian:2022} \\
$5/2$ & Bardeen & \cite{Bardeen,Ayon-Beato:2000mjt} \\
$3$ & Generalized Lorentzian & \cite{Sebastiani:2022regular} \\
$7/2,\,4,\,9/2$ & Generalized power-law density geometries & \cite{Wang:2026regular} \\
$n>3/2$ & Cored Zhao profiles ($\alpha=2,\ \beta=2n,\ \gamma=0$) & \cite{Zhao:1996,Batic:2022zhao} \\
$n\to\infty$ & Gaussian-smeared Schwarzschild (limit) & \cite{Nicolini:2005vd} \\
\hline\hline
\end{tabular}
\vspace{3pt}
\caption{Representative regular geometries contained in the power-law class. The last row denotes a geometric limit with $\ell=\lambda/\sqrt n$ fixed. The correspondence does not identify the underlying field theories.}\label{tab:geometries}
\end{table}

Several further geometries can be obtained by choosing particular values of $n$ in Eq.~\eqref{eq:regularmetric}. For $n=3$ we find
\begin{equation}
 h(r)=1-\frac{4M}{\pi r}\left[\arctan\left(\frac r\lambda\right)+\frac{r\lambda(r^2-\lambda^2)}{(r^2+\lambda^2)^2}\right],\label{eq:n3}
\end{equation}
which is the generalized Lorentzian geometry considered in \cite{Sebastiani:2022regular}. In the same spirit, the family obtained in \cite{Wang:2026regular} from generalized power-law density profiles is also contained in Eq.~\eqref{eq:regularmetric}. In their notation our subclass corresponds to the choice $(n_{\rm WB},\ell_{\rm WB})=(2,n)$, namely to density profiles proportional to $[1+(r/\lambda)^2]^{-n}$. For instance, for $n=7/2$, $4$ and $9/2$ the metric functions respectively read
\begin{align}
 h_{7/2}(r)&=1-\frac{Mr^2(2r^2+5\lambda^2)}{(r^2+\lambda^2)^{5/2}},\\
 h_4(r)&=1-\frac{4M}{\pi r}\left[\arctan\left(\frac r\lambda\right)+\frac{r\lambda(3r^4+8r^2\lambda^2-3\lambda^4)}{3(r^2+\lambda^2)^3}\right],\\
 h_{9/2}(r)&=1-\frac{Mr^2(8r^4+28r^2\lambda^2+35\lambda^4)}{4(r^2+\lambda^2)^{7/2}}.\label{eq:additionalmetrics}
\end{align}
This illustrates how a number of apparently different regular geometries can be viewed as members of a single underlying class.
\subsection{The Gaussian-smeared Schwarzschild limit}\label{sec:gaussian}

\begin{figure}[t]
 \centering
 \begin{subfigure}[b]{0.48\textwidth}
 \includegraphics[width=\linewidth]{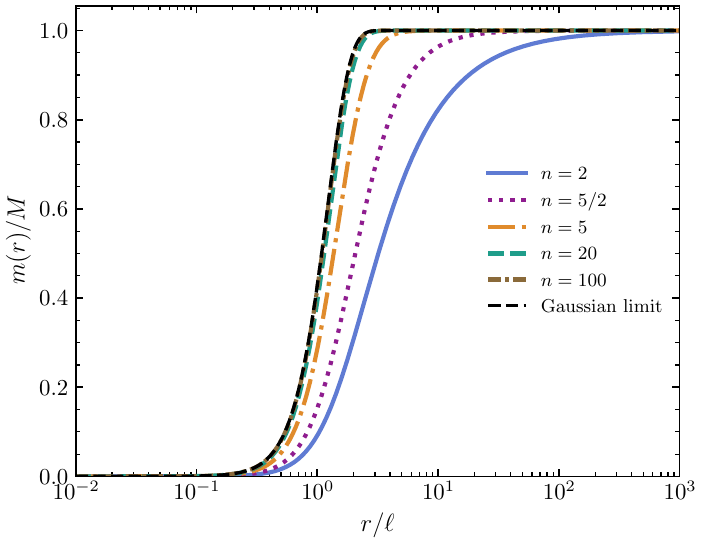}
 \caption{}\label{fig:geometry:a}
 \end{subfigure}\hfill
 \begin{subfigure}[b]{0.48\textwidth}
 \includegraphics[width=\linewidth]{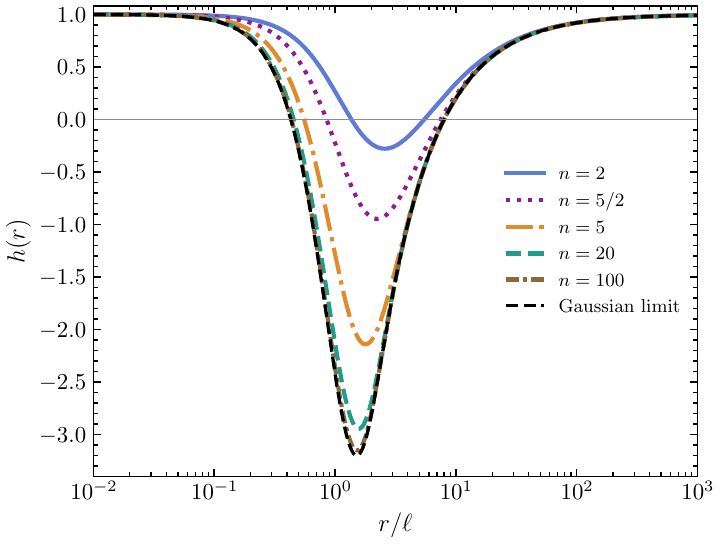}
 \caption{}\label{fig:geometry:b}
 \end{subfigure}
 \caption{(a) The normalized mass distribution $m(r)/M$ and (b) the metric function $h(r)$ for $n=2$, $5/2$, $5$, $20$ and $100$, together with the Gaussian limit (black dashed curve). In both panels the same color and line-style coding is used. The comparison is performed at fixed $M/\ell=4$ and $\ell=\lambda/\sqrt n$.}\label{fig:geometry}
\end{figure}

Another interesting geometry is recovered by taking $n\to\infty$ while keeping the rescaled length $\ell=\lambda/\sqrt n$ fixed. Then $(1+r^2/(n\ell^2))^{-n}\to e^{-r^2/\ell^2}$, while $\Gamma(n)/\Gamma(n-3/2)\sim n^{3/2}$. Hence the effective density approaches the Gaussian profile
\begin{equation}
 \rho(r)\to \frac{M}{\pi^{3/2}\ell^3}e^{-r^2/\ell^2},
\end{equation}
and the cumulative mass distribution converges to the standard Gaussian-smearing result. Integrating the limiting density, we obtain
\begin{equation}
 h(r)=1-\frac{2M}{r}\left[\operatorname{erf}\left(\frac r\ell\right)-\frac{2r}{\sqrt{\pi}\ell}e^{-r^2/\ell^2}\right].\label{eq:gaussmetric}
\end{equation}
This is the Gaussian-smeared Schwarzschild geometry of \cite{Nicolini:2005vd}, with $\ell=2\sqrt\Theta$. Figure~\ref{fig:geometry} illustrates how the finite-$n$ mass distributions and metric functions approach this limiting geometry. We stress that the Gaussian solution is obtained here as a geometric limit of the regular family. The detailed discussion of the corresponding large-$n$ construction is deferred to Appendix~\ref{app:gaussian}.

The above examples, summarized in Table~\ref{tab:geometries}, illustrate how geometries associated with different physical constructions can be accommodated within a common class of scalar-tensor actions. The following thermodynamic analysis applies to the regular power-law configurations for finite $n>3/2$.

\section{Thermodynamics of regular black holes}\label{sec:thermo}

\subsection{Reduced action and Hamiltonian formulation}

Having established the form and the properties of the regular geometries, we may now proceed with the extraction of their thermodynamic quantities by means of the Euclidean approach \cite{Gibbons:1976ue,Martinez:2004nb}. For a related Euclidean and Hamiltonian treatment of regular geometries in a different theory, see \cite{Simovic:2023thermo}. Throughout the thermodynamic analysis we will be occupied exclusively with the regular family of Sec.~\ref{sec:regular}, keeping $b$, $\lambda$ and $n$ fixed. The scalar parameter is therefore determined by the ADM mass through Eq.~\eqref{eq:qM}, which also dictates the form of its variation,
\begin{equation}
 \delta q=\frac{q}{2nM}\delta M.\label{eq:dq}
\end{equation}
In contrast to the coupling constants of the theory, the scalar parameter is thus allowed to vary, albeit not independently of the mass. Of particular importance in the Euclidean formulation is the contribution emanating from the linear time dependence of the scalar field, which we will examine in what follows.

Employing the ADM decomposition, we introduce the lapse function $N(r)$, which will act as a Lagrange multiplier, so that
\begin{equation}
 ds^2=-N(r)^2h(r)dt^2+\frac{dr^2}{h(r)}+r^2d\Omega^2,\qquad \Phi(t,r)=\chi(t)+\Psi(r).\label{eq:ADM}
\end{equation}
In what follows, a dot denotes differentiation with respect to the time coordinate. For the above ans\"atze, the kinetic term of the scalar field is given by
\begin{equation}
 X=\frac{\dot\chi^2}{2N^2h}-\frac{h\Psi'^2}{2}.\label{eq:LorentzX}
\end{equation}
Upon integrating out the angular coordinates in Eq.~\eqref{eq:action}, making use of $\ddot\chi=0$ as dictated by the linear time dependence of the scalar field and neglecting radial total derivatives, which are to be accounted by the appropriate boundary term, we obtain the reduced Lorentzian action \cite{Bakopoulos:2024ogt}. For the theory functionals of Eq.~\eqref{eq:monomial}, its explicit form reads
\begin{equation}
 \mathcal{I}=\int dt\,dr\left\{\frac{N}{2}\left[\frac{b(r^2+\lambda^2)}{\lambda^2}X^n-rh'-h+1\right]+\frac{b\dot\chi^2}{4N}X^{n-2}\left[X+(2n-1)rX'\right]\right\}.\label{eq:Lorentzreduced}
\end{equation}
Making use of the Wick rotation $t\rightarrow i\tau$, the line element becomes
\begin{equation}
 ds_E^2=N(r)^2h(r)d\tau^2+\frac{dr^2}{h(r)}+r^2d\Omega^2.\label{eq:Euclideanmetric}
\end{equation}
Under the same continuation, $dt=i\,d\tau$, while the Lorentzian time derivative of $\chi$ is $-i$ times its Euclidean counterpart. Thus, using $I_E=i\mathcal{I}$ in Eq.~\eqref{eq:Lorentzreduced} and including the boundary term, we arrive at
\begin{equation}
 I_E=\int_0^{\beta_\tau}d\tau\int_{r_h}^{\infty}dr\,\mathcal{L}_E-B,\qquad
 \mathcal{L}_E=\frac{N}{2}\left[rh'+h-1-\frac{b(r^2+\lambda^2)}{\lambda^2}X^n\right]+\frac{b\dot\chi^2}{4N}X^{n-2}\left[X+(2n-1)rX'\right].\label{eq:reduced}
\end{equation}
Here, $B$ denotes the boundary term and $\beta_\tau$ is the Euclidean period. On the Euclidean signature $\chi(\tau)=iq\tau$ and
\begin{equation}
 X=-\frac{\dot\chi^2}{2N^2h}-\frac{h\Psi'^2}{2}.\label{eq:EuclideanX}
\end{equation}
We encode the radial scalar degree of freedom in $X$ and regard $X$ and $\chi$ as independent field variables when deriving the local equations of motion and the corresponding surface terms.

From Eq.~\eqref{eq:reduced} we identify the Euclidean momentum density conjugate to the scalar field,
\begin{equation}
 P=\frac{\partial\mathcal{L}_E}{\partial\dot\chi}=\frac{b\dot\chi}{2N}X^{n-2}\left[X+(2n-1)rX'\right].\label{eq:P}
\end{equation}
Note that $P$ is imaginary on the analytically continued solution, consistently with the imaginary time-dependent part of the scalar field. Performing the Legendre transformation, $\mathcal{H}=P\dot\chi-\mathcal{L}_E$, the Hamiltonian density reads
\begin{equation}
 \mathcal{H}=-\frac{N}{2}\left[rh'+h-1-\frac{b(r^2+\lambda^2)}{\lambda^2}X^n\right]+\frac{NP^2 X^{2-n}}{b\left[X+(2n-1)rX'\right]}.\label{eq:H}
\end{equation}
The Legendre transformation is well defined in the exterior of the regular black holes: on the solution the factor $X+(2n-1)rX'$ vanishes only at $r=\lambda/\sqrt{4n-3}$, which lies inside of the outer horizon, as follows from the maximum of $m(r)/r$ discussed in Sec.~\ref{sec:regular}. The corresponding first-order bulk action is $\int d\tau dr(P\dot\chi-\mathcal{H})$. Since the scalar field is not periodic but changes by a constant shift $iq\beta_\tau$ around the Euclidean period, the first term does not vanish even for a static momentum. In particular, the vanishing of the Hamiltonian constraint on the solution is not sufficient to make this bulk action vanish. To proceed, we integrate the canonical term by parts in $\tau$,
\begin{equation}
 \int_0^{\beta_\tau}d\tau\int_{r_h}^{\infty}dr\,P\dot\chi=\left[\chi\int_{r_h}^{\infty}P\,dr\right]_0^{\beta_\tau}-\int_0^{\beta_\tau}d\tau\int_{r_h}^{\infty}dr\,\chi\dot P.\label{eq:timelegendre}
\end{equation}
Since theories yield equivalent solutions up to boundary terms, in the action we will keep the second term of Eq. ~\eqref{eq:timelegendre}, while the boundary functional $B$ will encode the contribution of the first term in Eq. ~\eqref{eq:timelegendre}. The Euclidean action to be completed by the remaining boundary term is then
\begin{equation}
 I_E=\int_0^{\beta_\tau}d\tau\int_{r_h}^{\infty}dr\left(-\chi\dot P-\mathcal{H}\right)-B.\label{eq:canonical}
\end{equation}
This transformation exchanges the temporal scalar boundary variation from a variation of $\chi$ to one of the integrated momentum. In accordance with Eq.~\eqref{eq:dq}, the momentum is not independently fixed on the regular family. Its surface variation must therefore be accounted for by the remaining boundary functional.

Varying Eq.~\eqref{eq:canonical} with respect to $h,N,X,P$ and $\chi$ and integrating by parts, we obtain
\begin{align}
 \delta I_E={}&\int_0^{\beta_\tau}d\tau\int_{r_h}^{\infty}dr\left[E_h\delta h+E_N\delta N+E_X\delta X+\left(\dot\chi-\frac{\partial\mathcal H}{\partial P}\right)\delta P-\left(\dot P+\frac{\partial\mathcal H}{\partial\chi}\right)\delta\chi\right]\nonumber\\
 &+\int_0^{\beta_\tau}d\tau\left[\frac{Nr}{2}\delta h+\frac{(2n-1)rNP^2X^{2-n}}{b\left[X+(2n-1)rX'\right]^2}\delta X\right]_{r_h}^{\infty}-\left[\chi\int_{r_h}^{\infty}\delta P\,dr\right]_0^{\beta_\tau}-\delta B,\label{eq:fullvariation}
\end{align}
where $E_h$, $E_N$ and $E_X$ are the Euler--Lagrange expressions associated with the respective fields. The coefficients of the scalar canonical variations take the familiar Hamiltonian form, with $\partial\mathcal H/\partial\chi=0$ by virtue of the shift symmetry.
The radial and temporal surface contributions in Eq.~\eqref{eq:fullvariation} will be evaluated in Sec.~\ref{sec:boundary}. From the bulk variation in Eq.~\eqref{eq:fullvariation}, we obtain the field equations. In particular, the $h$ variation implies $N'=0$, whereas the $P$ variation recovers Eq.~\eqref{eq:P}. Since $\chi$ depends on $\tau$ only, its variation gives $\partial_\tau\int_{r_h}^{\infty}P\,dr=0$ at fixed radial endpoints. On the static solution $\dot P=0$ identically. The lapse equation is the Hamiltonian constraint $\mathcal{H}=0$. After making use of the momentum equation, the variation with respect to $X$ gives
\begin{equation}
 2n(r^2+\lambda^2)N^3X+n\lambda^2N\dot\chi^2-(2n-1)r\lambda^2 N'\dot\chi^2=0,\label{eq:Xeq}
\end{equation}
where the nontrivial scalar branch is understood. Setting $N=1$ by normalizing the time coordinate at infinity and $\dot\chi=iq$, we recover the expression for $X$ in Eq.~\eqref{eq:X}, while the lapse equation leads precisely to Eq.~\eqref{eq:field} for $S(X)=X^n$. Hence the solutions of Sec.~\ref{sec:theory} are recovered through the Euclidean variation. Both terms in the bulk integrand of Eq.~\eqref{eq:canonical} vanish on these solutions, and consequently $I_E=-B$ on shell. In the following subsection, we will compute the variation of the boundary term, $\delta B$ in order to have  a well defined variational procedure $\delta I_E = 0$.

\subsection{Boundary terms}\label{sec:boundary}

In order to evaluate the boundary functional $B$, we must require that the surface contributions emanating from the variation of Eq.~\eqref{eq:canonical} are cancelled. Holding the Euclidean period fixed during the variation and evaluating the surface coefficients on the static solution, the cancellation of the surface terms in Eq.~\eqref{eq:fullvariation} requires, 
\begin{equation}
 \delta B=\beta_\tau\left[\frac{Nr}{2}\delta h+\frac{(2n-1)rNP^2X^{2-n}}{b\left[X+(2n-1)rX'\right]^2}\delta X\right]_{r_h}^{\infty}-\left[\chi\int_{r_h}^{\infty}\delta P\,dr\right]_0^{\beta_\tau}.\label{eq:boundary}
\end{equation}
The first two terms are radial surface contributions, whereas the last one arises from the variation of $-\chi\dot P$ with respect to $P$. The radial integral of the momentum variation must be evaluated after the field equations have been obtained. 

In view of the regularity condition, all scalar variations along the family can be expressed in terms of the mass variation. Indeed, employing Eqs.~\eqref{eq:X}, \eqref{eq:P} and \eqref{eq:dq}, we obtain at fixed $r$
\begin{equation}
 P=\frac{ibq}{2}X^{n-2}\left[X+(2n-1)rX'\right],\qquad
 \delta X=\frac{X}{nM}\delta M,\qquad
 \delta P=\frac{2n-1}{2nM}P\,\delta M.\label{eq:variations}
\end{equation}
For convenience, we separate the variation in Eq.~\eqref{eq:boundary} into two parts, $\delta B=\delta B_{\rm metric}+\delta B_{\rm scalar}$. The former comprises the term proportional to the variation of the metric function, $\delta B_{\rm metric}=\beta_\tau[Nr\delta h/2]_{r_h}^{\infty}$. The latter comprises the terms proportional to $\delta X$ and $\delta P$. Employing Eq.~\eqref{eq:variations}, the two scalar contributions can now be combined as follows:
\begin{align}
 \delta B_{\rm scalar}&=\frac{\beta_\tau b(2n-1)q^2}{4nM}\left\{-\left[rX^{n-1}\right]_{r_h}^{\infty}
 +\int_{r_h}^{\infty}\left[X^{n-1}+(2n-1)rX^{n-2}X'\right]dr\right\}\delta M\nonumber\\
 &=\frac{\beta_\tau b(2n-1)q^2}{4M}\int_{r_h}^{\infty}rX^{n-2}X'\,dr\,\delta M
 =-\frac{\beta_\tau b(2n-1)}{M\lambda^2}\int_{r_h}^{\infty}r^2X^n\,dr\,\delta M.\label{eq:scalarcombined}
\end{align}
In the last step we made use of $X'=-4rX^2/(q^2\lambda^2)$. The advantage of combining the two scalar terms in this manner is that the remaining radial integral is directly related to the mass distribution of the regular geometry. Indeed, introducing the mass function through $h(r)=1-2m(r)/r$, Eq.~\eqref{eq:field} gives
\begin{equation}
 m'(r)=-\frac{b(2n-1)}{\lambda^2}r^2X^n.\label{eq:massdensity}
\end{equation}
Since $m(r_h)=r_h/2$ and $m(r\rightarrow\infty)=M$, the scalar contribution to the boundary variation assumes the simple form
\begin{equation}
 \delta B_{\rm scalar}=\frac{\beta_\tau}{M}\left(M-\frac{r_h}{2}\right)\delta M.\label{eq:scalarB}
\end{equation}
Let us now turn to the remaining contribution, emanating from the variation of the metric function. The asymptotic behavior $h=1-2M/r+o(r^{-1})$ implies $r\delta h/2\rightarrow-\delta M$ at infinity. At the horizon the variation of $h(r_h)=0$ yields
\begin{equation}
 \delta h(r_h)=-h'(r_h)\delta r_h=-\frac{4\pi}{\beta_\tau}\delta r_h,\label{eq:horvar}
\end{equation}
where we have made use of the periodicity condition $\beta_\tau=4\pi/h'(r_h)$ required to avoid a conical singularity in the Euclidean geometry at the nondegenerate outer horizon, after setting $N=1$. Hence, the metric contribution to Eq.~\eqref{eq:boundary} is given by
\begin{equation}
 \delta B_{\rm metric}=-\beta_\tau\delta M+2\pi r_h\delta r_h.\label{eq:metricB}
\end{equation}
Combining Eqs.~\eqref{eq:scalarB} and \eqref{eq:metricB}, we arrive at the total variation of the Euclidean action,
\begin{equation}
 \delta I_E=-\delta B=\beta_\tau\frac{r_h}{2M}\delta M-2\pi r_h\delta r_h.\label{eq:regularvariation}
\end{equation}
We thus observe that, although the scalar hair of the regular configurations is secondary, its contribution does not disappear from the surface variation. Rather, by virtue of the relation between the scalar parameter and the mass, it modifies the coefficient of $\delta M$, a feature which will prove crucial for the identification of the thermodynamic energy in the following.

\subsection{Free energy and thermodynamic quantities}\label{sec:freeenergy}

For the regular geometries of Eq.~\eqref{eq:regularmetric}, the horizon condition determines the ADM mass in terms of the horizon radius according to
\begin{equation}
 M(r_h)=\frac{3\sqrt{\pi}\lambda^3\Gamma(n-3/2)}{8r_h^2\Gamma(n){}_2F_1\left(\frac32,n;\frac52;-\frac{r_h^2}{\lambda^2}\right)}.\label{eq:horizonM}
\end{equation}
The regularity of the Euclidean metric in Eq.~\eqref{eq:Euclideanmetric} at the outer horizon implies $T=\beta_\tau^{-1}=h'(r_h)/(4\pi)$ for $N=1$. Hence, making use of the metric function in Eq.~\eqref{eq:regularmetric}, the Hawking temperature reads
\begin{equation}
 T(r_h)=\frac{1}{4\pi r_h}\left[1-\frac{3(1+r_h^2/\lambda^2)^{-n}}{{}_2F_1\left(\frac32,n;\frac52;-\frac{r_h^2}{\lambda^2}\right)}\right].\label{eq:T}
\end{equation}
Making use of Eq.~\eqref{eq:horizonM} in Eq.~\eqref{eq:regularvariation}, and integrating the variation at fixed $\beta_\tau$, we obtain\footnote{Here we use the identity $\frac{d}{dr}[r^3{}_2F_1(\frac32,n;\frac52;-r^2/\lambda^2)]=3r^2(1+r^2/\lambda^2)^{-n}$.}
\begin{equation}
 I_E=\beta_\tau\left[\frac{r_h}{2}-\frac32\int\frac{(1+r_h^2/\lambda^2)^{-n}}{{}_2F_1\left(\frac32,n;\frac52;-\frac{r_h^2}{\lambda^2}\right)}d r_h\right]-\pi r_h^2.\label{eq:IE}
\end{equation}
Integration constants related to the zero of the free energy and entropy are set to zero.

Within the reduced boundary prescription adopted here, we identify $I_E=\beta_\tau\mathcal{F}$ and write $\mathcal{F}=\mathcal{M}-T\mathcal{S}$, since there is no independently variable scalar charge on the regular branch. More explicitly, Eq.~\eqref{eq:IE} yields the reduced free-energy functional
\begin{equation}
 \mathcal{F}(T,r_h)=\frac{r_h}{2}-\frac32\int\frac{(1+r_h^2/\lambda^2)^{-n}}{{}_2F_1\left(\frac32,n;\frac52;-\frac{r_h^2}{\lambda^2}\right)}dr_h-\pi Tr_h^2.\label{eq:F}
\end{equation}
It is stationary with respect to $r_h$ precisely when $T$ is given by Eq.~\eqref{eq:T}. The entropy and thermodynamic energy obtained from $\mathcal{S}=-d\mathcal{F}/dT$ and $\mathcal{M}=\mathcal{F}+T\mathcal{S}$ are therefore
\begin{align}
 \mathcal{S}&=\pi r_h^2=\frac{A_h}{4},\label{eq:entropy}\\
 \mathcal{M}&=\frac{r_h}{2}-\frac32\int\frac{(1+r_h^2/\lambda^2)^{-n}}{{}_2F_1\left(\frac32,n;\frac52;-\frac{r_h^2}{\lambda^2}\right)}dr_h.\label{eq:energy}
\end{align}
It is interesting to observe that the entropy respects the usual area law, despite the nonminimal coupling between the scalar field and curvature. On the other hand, the thermodynamic energy associated with the reduced action does not coincide with the ADM mass of the black hole. Their variations are related through
\begin{equation}
 d\mathcal{M}=\frac{r_h}{2M}dM.\label{eq:energyrelation}
\end{equation}
Making use of Eq.~\eqref{eq:T} in the derivative of Eq.~\eqref{eq:energy}, one can readily verify the first thermodynamic law for the regular family,
\begin{equation}
 d\mathcal{M}=T\,d\mathcal{S}.\label{eq:firstlaw}
\end{equation}
The difference between $\mathcal{M}$ and $M$ can thus be traced back to the scalar contribution in Eq.~\eqref{eq:scalarB}, rather than to a modification of the geometric definition of the ADM mass. In particular, the identification of $\mathcal{M}$ as the energy of the reduced thermodynamic potential is tied to the boundary prescription in Eq.~\eqref{eq:canonical}.

As an illustrative example, we focus once again on the Bardeen geometry, for which $n=5/2$. The temperature and ADM mass take the simple forms
\begin{equation}
 T=\frac{r_h^2-2\lambda^2}{4\pi r_h(r_h^2+\lambda^2)},\qquad M=\frac{(r_h^2+\lambda^2)^{3/2}}{2r_h^2}.\label{eq:bardeenthermo}
\end{equation}
In this case the integral entering Eq.~\eqref{eq:energy} is elementary, and thus the energy, entropy and equilibrium free energy can all be expressed in closed form:
\begin{align}
 \mathcal{M}&=\frac{r_h}{2}-\frac{3\lambda}{2}\arctan\left(\frac{r_h}{\lambda}\right),\qquad \mathcal{S}=\pi r_h^2,\label{eq:bardeenenergy}\\
 \mathcal{F}&=\frac{r_h(r_h^2+4\lambda^2)}{4(r_h^2+\lambda^2)}-\frac{3\lambda}{2}\arctan\left(\frac{r_h}{\lambda}\right).\label{eq:bardeenF}
\end{align}
Indeed, $d\mathcal{M}/dr_h=(r_h^2-2\lambda^2)/[2(r_h^2+\lambda^2)]=2\pi r_h T$, as dictated by Eq.~\eqref{eq:firstlaw}. The nonextremal outer-horizon branch corresponds to $r_h>\sqrt{2}\lambda$. In the large-radius limit, $T$ approaches the Schwarzschild temperature and the two energies have the same leading behavior, while their finite difference depends on the choice of reference energy. These results explicitly demonstrate the role of the scalar sector even when the metric of the black hole is identical to a geometry arising in a different gravitational theory.

\section{Thermodynamic properties of regular black holes}
\label{sec:properties}

\begin{figure}[t]
 \centering
 \begin{subfigure}[b]{0.48\textwidth}
 \includegraphics[width=\linewidth]{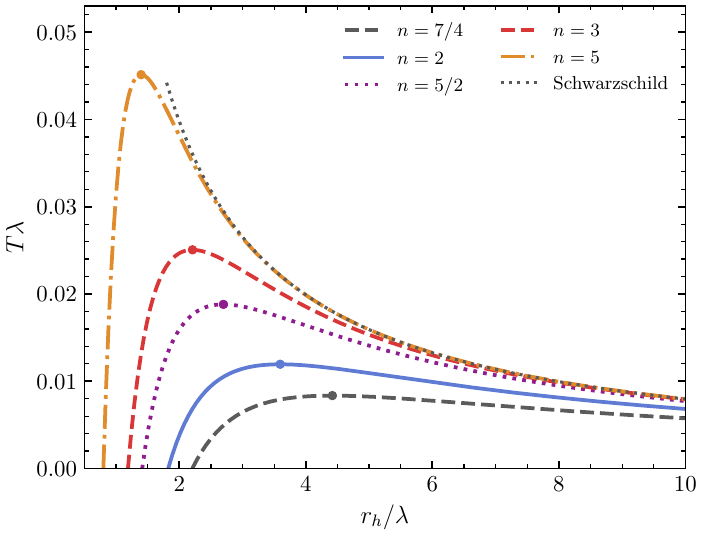}
 \caption{}\label{fig:thermal:a}
 \end{subfigure}\hfill
 \begin{subfigure}[b]{0.48\textwidth}
 \includegraphics[width=\linewidth]{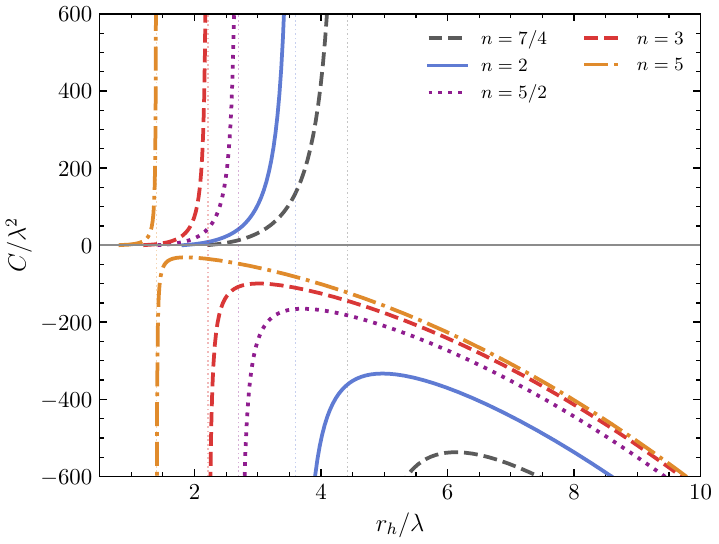}
 \caption{}\label{fig:thermal:b}
 \end{subfigure}
 \caption{(a) Hawking temperature and (b) heat capacity of the outer-horizon branch for $n=7/4$, $2$, $5/2$, $3$ and $5$. In both panels the same color and line-style coding is used. The dots in (a) and the vertical lines in (b) mark the temperature maxima. The Schwarzschild temperature is shown for comparison in panel (a).}
 \label{fig:thermal}
\end{figure}

Having derived the thermodynamic quantities of the regular black-hole family, we now examine their physical properties. The solutions obtained here exhibit a thermal behavior similar to that of other regular black holes \cite{Myung:2007cooling,Batic:2022zhao}. In Fig.~\ref{fig:thermal}(a), we depict the Hawking temperature as a function of the horizon radius for several values of $n$. Starting from the extremal configuration, where the temperature vanishes, the temperature increases, reaches a maximum and subsequently decreases towards the Schwarzschild temperature. We also observe that increasing $n$ at fixed $\lambda$ shifts the extremal configuration towards smaller horizon radii and increases the maximum temperature.

To examine the local thermodynamic stability of the solutions, we calculate the heat capacity, which, upon employing the first law, takes the form
\begin{equation}
 C=\frac{d\mathcal M}{dT}
 =2\pi r_h T\left(\frac{dT}{dr_h}\right)^{-1}.
 \label{eq:heatcapacity}
\end{equation}
As illustrated in Fig.~\ref{fig:thermal}(b), the smaller black holes possess a positive heat capacity and are thus locally thermodynamically stable within the reduced thermodynamic description. At the maximum of the temperature, the heat capacity diverges and changes sign. The larger black holes exhibit a negative heat capacity, approaching the Schwarzschild value $C_{\rm Sch}=-2\pi r_h^2$ in the large-radius limit.

While the above thermal properties are common to several families of regular black holes, a particularly interesting feature of our solutions concerns the energy entering the first law. As demonstrated in Sec.~\ref{sec:thermo}, this energy does not coincide with the ADM mass. Instead, the two quantities are related through
\begin{equation}
 \frac{d\mathcal M}{dM}=\frac{r_h}{2M}.
 \label{eq:massratio}
\end{equation}
Similar modifications of the first law have been encountered in the context of regular black holes supported by nonlinear electrodynamics \cite{Ma:2014firstlaw,Toshmatov:2026firstlaw}. In the present case, however, this relation follows directly from the contribution of the scalar field to the variation of the action. It is therefore interesting to examine how significant the difference between the two energies is and whether it disappears as the geometry approaches the Schwarzschild solution.

\begin{figure}[t]
 \centering
 \begin{subfigure}[b]{0.48\textwidth}
 \includegraphics[width=\linewidth]{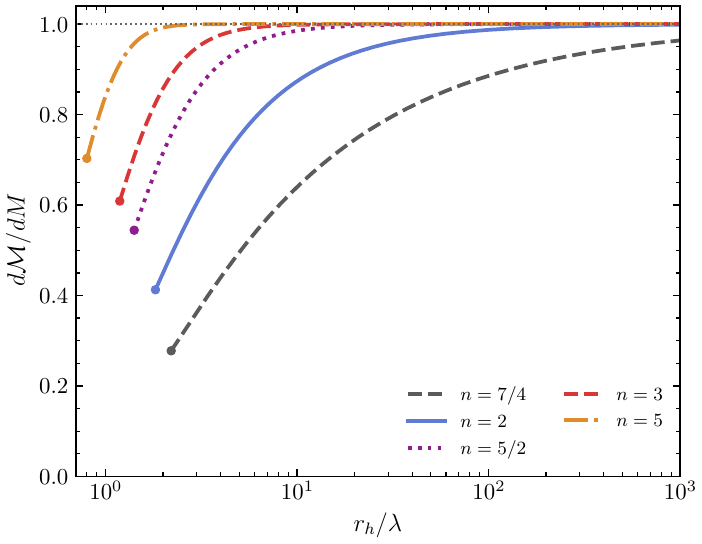}
 \caption{}\label{fig:energies:a}
 \end{subfigure}\hfill
 \begin{subfigure}[b]{0.48\textwidth}
 \includegraphics[width=\linewidth]{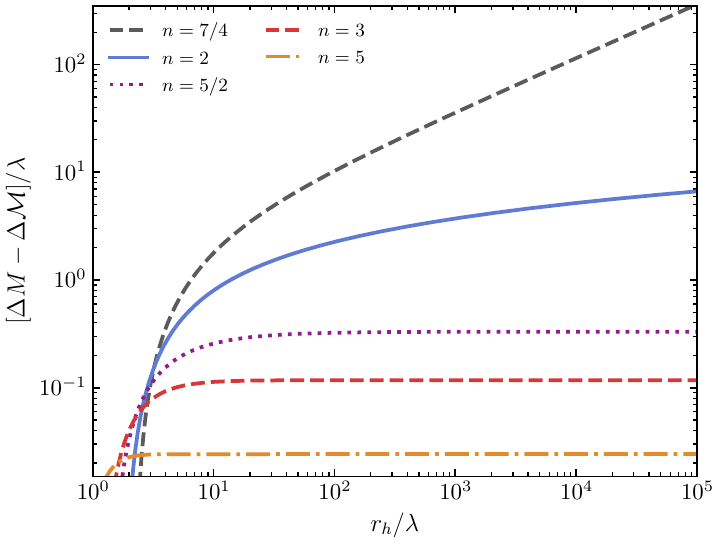}
 \caption{}\label{fig:energies:b}
 \end{subfigure}
 \caption{(a) The ratio $d\mathcal M/dM$ and (b) the difference $(\Delta M-\Delta\mathcal M)/\lambda$, for $n=7/4$, $2$, $5/2$, $3$ and $5$. In both panels the same color and line-style coding is used. Panel (a) employs a logarithmic horizontal axis in order to display the gradual approach to unity. In panel (b) both axes are logarithmic and the extremal configuration of each theory sets the reference.}
 \label{fig:energies}
\end{figure}

The ratio $d\mathcal M/dM$ is depicted in Fig.~\ref{fig:energies}(a) for several values of $n$. For all the solutions considered here, we have
\begin{equation}
 0<\frac{d\mathcal M}{dM}<1.
\end{equation}
Consequently, an increase in the ADM mass is accompanied by a smaller increase in the thermodynamic energy. As the horizon radius increases, the ratio gradually approaches unity, recovering the differential relation between mass and energy of the Schwarzschild solution. However, the fact that the variations of the two energies become equal does not necessarily imply that their difference vanishes or even approaches a finite value.

To investigate this issue, we consider the energy difference relative to the extremal configuration of each theory,
\begin{equation}
 \Delta M-\Delta\mathcal M,
\end{equation}
where
\begin{equation}
 \Delta M=M-M_{\rm ext},\qquad
 \Delta\mathcal M=\mathcal M-\mathcal M_{\rm ext}.
\end{equation}
This choice allows us to compare the two energies independently of the integration constant entering the definition of $\mathcal M$. From their differential relation, we obtain
\begin{equation}
 \frac{d(M-\mathcal M)}{dr_h}
 =\left(1-\frac{r_h}{2M}\right)\frac{dM}{dr_h}.
 \label{eq:Dprime}
\end{equation}
Employing the expression for the ADM mass derived in the previous section, we find that, for large horizon radii,
\begin{equation}
 1-\frac{r_h}{2M}
 \sim a_n\left(\frac{r_h}{\lambda}\right)^{3-2n},
 \label{eq:massfalloff}
\end{equation}
where
\begin{equation}
 a_n=\frac{4\Gamma(n)}
 {\sqrt{\pi}(2n-3)\Gamma(n-3/2)}.
\end{equation}
Since $dM/dr_h\to1/2$ in the same limit, integration reveals three qualitatively different behaviors,
\begin{equation}
 \frac{M-\mathcal M}{\lambda}=
 \begin{cases}
 \displaystyle
 \frac{a_n}{4(2-n)}
 \left(\frac{r_h}{\lambda}\right)^{4-2n}
 [1+o(1)], & \frac32<n<2,\\[10pt]
 \displaystyle
 \frac{2}{\pi}\ln\left(\frac{r_h}{\lambda}\right)
 +\mathcal O(1), & n=2,\\[10pt]
 \displaystyle
 D_\infty-\frac{a_n}{4(n-2)}
 \left(\frac{r_h}{\lambda}\right)^{4-2n}
 +o\left[\left(\frac{r_h}{\lambda}\right)^{4-2n}\right],
 & n>2,
 \end{cases}
 \label{eq:asymptoticD}
\end{equation}
where $D_\infty$ is a finite constant that depends on the choice of the reference energy.

These three cases are illustrated in Fig.~\ref{fig:energies}(b). For $3/2<n<2$, the difference between the two energies increases as a power of the horizon radius. For $n>2$, it approaches a finite value. Interestingly, the Lorentzian-smeared Schwarzschild geometry, corresponding to $n=2$, separates these two regimes and exhibits a logarithmic growth of the energy difference.
This distinction can be understood in terms of the asymptotic decay of the effective density profile,
\begin{equation}
 \rho(r)\propto r^{-2n}.
\end{equation}
For smaller values of $n$, the effective density extends further away from the central region, and its contribution to the difference between the two energies remains significant even for large black holes. For larger values of $n$, the density decays more rapidly and the energy difference eventually approaches a constant.

More generally, for regular geometries admitting the same differential relation between the ADM mass and the thermodynamic energy, an asymptotic behavior of the form
\begin{equation}
 1-\frac{r_h}{2M}\propto r_h^{-p}
\end{equation}
leads to a power-law growth of the energy difference for $0<p<1$, a logarithmic growth for $p=1$ and a finite difference for $p>1$. In our family of solutions, $p=2n-3$. Thus, although the Schwarzschild limit is recovered geometrically and $\mathcal M/M\to1$ for every $n>3/2$, the difference between the ADM mass and the thermodynamic energy retains information about the asymptotic behavior of the regular geometry.

\section{Conclusions}\label{sec:conclusions}

In this work, we have been occupied with the construction and thermodynamics of regular black holes within the framework of shift and parity symmetric beyond Horndeski gravity. Starting from the family of solutions featuring primary scalar hair, we have seen how the freedom associated with the independent scalar parameter $q$ can be used to eliminate the central curvature singularity. Upon imposing the regularity condition, the scalar hair becomes secondary. An important feature of this procedure is that neither the mass nor the scalar parameter needs to be introduced into the action functionals. For a fixed theory, the ADM mass remains free to vary along a regular branch, a property that is particularly useful in the subsequent thermodynamic analysis.

It is worth recalling that the construction presented here is not restricted to the particular subclass that we have investigated in detail. The general choice of $S(X)$ in the form of a power series gives access to a considerably larger set of regular geometries, with the different terms of the series contributing to the metric function. In this more general case the regularity condition provides the mass in terms of the scalar parameter, but its inversion need not admit a closed analytical expression. For simplicity, in the present work we have chosen to present and study the power-law subclass $S(X)=X^n$, for which the regularity condition can be explicitly solved for the magnitude of $q$ in terms of $M$. This allows us to eliminate the scalar parameter from the metric and to express the regular solutions entirely in terms of the ADM mass and the fixed coupling constants of the theory. Despite this restriction, as our analysis reveals, the resulting subclass is sufficiently rich to encompass a number of geometries of particular interest.

One of the main results of our analysis concerns the correspondence between this class of scalar-tensor theories and regular geometries that have been studied in different theoretical frameworks. The Dymnikova, Lorentzian-smeared Schwarzschild and Bardeen geometries are recovered for particular values of the power-law exponent, together with several further regular metrics. The entire family corresponds to a cored subclass of the Zhao density profiles, while a rescaling of the characteristic length at large exponent yields the Gaussian-smeared Schwarzschild geometry. The density profiles and the radial equation of state employed in effective matter constructions are therefore reproduced by the scalar-tensor field equations rather than being independently imposed as matter sources. These correspondences refer to the geometry and do not imply equivalence of the underlying theories or their physical perturbations.

Having established these geometric correspondences, we proceeded to investigate the Euclidean thermodynamics of the regular family by keeping all coupling constants fixed and accounting for the variations of the scalar parameter required by regularity. The scalar sector gives rise to a nonvanishing temporal boundary contribution. Within the adopted variational procedure, the energy $\mathcal M$ extracted from the Euclidean action satisfies $d\mathcal M=(r_h/2M)dM$, while the Hawking temperature retains its geometric value and the entropy obeys the area law. 
Our thermal analysis reveals the existence of an extremal configuration, a single maximum of the Hawking temperature and a positive heat capacity on the near-extremal branch for all the values of $n$ examined. Increasing the exponent at fixed characteristic length decreases the extremal radius and increases the maximum temperature. In addition, the difference between the ADM mass and the reduced thermodynamic energy exhibits three qualitatively different asymptotic behaviors. Although their ratio tends to unity at large horizon radius, their difference grows as a power for $3/2<n<2$, grows logarithmically for $n=2$ and approaches a finite constant for $n>2$. The Lorentzian geometry is precisely the marginal case. This distinction can be traced to the asymptotic decay of the energy density profile and illustrates the importance of the scalar contribution even in the regime where the geometry approaches Schwarzschild.

Overall, the present analysis illustrates the role that primary scalar hair can play in the study of regular black holes. On the one hand, it provides the freedom necessary to regularize a broad class of geometries within a common scalar-tensor framework. On the other hand, even after the hair becomes secondary, the scalar sector continues to contribute nontrivially to the thermodynamics of the solutions. The possibility of deriving both the geometry and its thermodynamic description from the same gravitational action provides a useful basis for investigating further members of this class.

\begin{acknowledgments}
\noindent Athanasios Bakopoulos gratefully acknowledges support from ``Atracci\'{o}n de Talento Investigador Cesar Nombela'' of the Comunidad de Madrid under the grant number 2024-T1/COM-31385.
\end{acknowledgments}

\appendix
\addtocontents{toc}{\protect\HideAppendixSubsections}
\section{Parametrization of the regular family for a generic \texorpdfstring{$S(X)$}{S(X)}}\label{app:series}

In Sec.~\ref{sec:regular} we restricted our analysis to a power-law action functional. Here we briefly discuss how the construction can be extended to the generic function of Eq.~\eqref{eq:series}. The condition for regularity can be written equivalently as
\begin{equation}
 M(q)=-\frac{b}{\lambda^2}\int_0^{\infty}r^2\left[2XS_X(X)-S(X)\right]dr,\qquad X=\frac{q^2}{2(1+r^2/\lambda^2)}.\label{eq:appM}
\end{equation}
This expression reproduces Eq.~\eqref{eq:generalregularity} by integrating term by term. The regular metric can then always be written as $h=1-2m(r;q)/r$, where
\begin{equation}
 m(r;q)=-\frac{b}{\lambda^2}\int_0^r \rho^2\left[2XS_X(X)-S(X)\right]d\rho.\label{eq:appm}
\end{equation}
In particular, $m(0;q)=0$ and $m(\infty;q)=M(q)$. The above representation is explicit in the scalar parameter even when the regularity relation cannot be inverted analytically.

If $dM/dq\ne0$, one may instead locally parametrize the same family by the ADM mass, using $dq/dM=(dM/dq)^{-1}$. For example, if all the nonvanishing coefficients $-bc_n$ are positive and $q>0$, Eq.~\eqref{eq:generalregularity} is strictly increasing with $q$ and the inversion is unique on its range. In the presence of contributions with different signs, different branches may exist and the invertibility has to be examined separately. Thus it is not the regularity requirement itself that necessitates the choice of a single power of $X$.

To illustrate an additional simplification afforded by the latter choice, define the contribution of each power to the ADM mass as
\begin{equation}
 M_n(q)=-\frac{\sqrt{\pi}b\lambda}{4}(2n-1)c_n\left(\frac{q^2}{2}\right)^n\frac{\Gamma(n-3/2)}{\Gamma(n)}.
\end{equation}
Then $M=\sum_n M_n$ and the normalized mass distribution, for $M\ne0$, reads
\begin{equation}
 \frac{m(r;q)}{M}=\sum_n\frac{M_n(q)}{M(q)}\frac{4r^3\Gamma(n)}{3\sqrt{\pi}\lambda^3\Gamma(n-3/2)}{}_2F_1\left(\frac32,n;\frac52;-\frac{r^2}{\lambda^2}\right).\label{eq:appProfile}
\end{equation}
Each radial profile in the sum tends to unity at infinity. For a generic $S(X)$, its relative weight depends on $q$ and hence generally on the mass. For a single power, the normalized mass distribution is independent of the mass and is determined exclusively by the theory parameters $n$ and $\lambda$. Therefore the power-law choice allows us to vary the overall mass of the configuration without simultaneously changing the normalized radial profile. These simplifications motivate its use in the main text, while the general construction remains available for more elaborate choices of the action functionals.

\section{Equivalence with regular geometries generated by Zhao density profiles}\label{app:zhao}

The metric function obtained in Ref.~\cite{Batic:2022zhao} for the cored Zhao density profiles is expressed in terms of the incomplete beta function as
\begin{equation}
 g_{00}(x)=1-\frac{2M}{r_0 B(p_Z+1,q_Z+1)}
 \left(\frac{1-x}{x}\right)^{1/\alpha}B_x(p_Z+1,q_Z+1),
\end{equation}
where $p_Z$ and $q_Z$ denote the parameters $p$ and $q$ of that reference, respectively, and
\begin{equation}
 x=\frac{(r/r_0)^\alpha}{1+(r/r_0)^\alpha},\qquad
 p_Z+1=\frac{3}{\alpha},\qquad q_Z+1=\frac{\beta-3}{\alpha}.
\end{equation}
Using the identification in Eq.~\eqref{eq:zhaomap}, we obtain $p_Z+1=3/2$, $q_Z+1=n-3/2$ and $x=r^2/(r^2+\lambda^2)$. The metric function then takes the form
\begin{equation}
 h(r)=1-\frac{2M}{r}\frac{B_x(3/2,n-3/2)}{B(3/2,n-3/2)}.
\end{equation}
For $n>3/2$, the complete beta function satisfies
\begin{equation}
 B\left(\frac32,n-\frac32\right)
 =\frac{\sqrt{\pi}\,\Gamma(n-3/2)}{2\Gamma(n)}.
\end{equation}
Moreover, using the substitution $t=u^2/(1+u^2)$ in the definition of the incomplete beta function, we find
\begin{equation}
\begin{aligned}
 B_x\left(\frac32,n-\frac32\right)
 &=\int_0^x t^{1/2}(1-t)^{n-5/2}dt
 =2\int_0^{r/\lambda}\frac{u^2}{(1+u^2)^n}du\\
 &=\frac{2r^3}{3\lambda^3}{}_2F_1\left(\frac32,n;\frac52;-\frac{r^2}{\lambda^2}\right).
\end{aligned}
\end{equation}
Substituting these identities into the metric function yields exactly Eq.~\eqref{eq:regularmetric}, establishing the geometric equivalence for $\alpha=2$, $\gamma=0$ and $\beta=2n>3$.

\section{The Gaussian limit and the power-series family}\label{app:gaussian}

The Gaussian geometry in Sec.~\ref{sec:gaussian} is a limit of the power-law family rather than a solution at a finite value of $n$. A convergent expansion of $S(X)$ in positive powers of $X^{1/s}$ for a fixed positive integer $s$ cannot reproduce the Gaussian exactly. Since $X\sim q^2\lambda^2/(2r^2)$ at large radius, the first nonvanishing coefficient of $2XS_X-S$ in such a series necessarily produces a power-law tail of the effective density. A Gaussian would instead require $2XS_X-S\propto\exp[-q^2\lambda^2/(2\ell^2 X)]$, a function nonanalytic at $X=0$. This argument assumes a series convergent in a neighborhood of $X=0$.

For the rescaled limit $\lambda=\sqrt n\,\ell$, the regularity relation implies
\begin{equation}
 b\left(\frac{q^2}{2}\right)^n\longrightarrow-\frac{2M}{\sqrt\pi\ell},\qquad bX(r)^n\longrightarrow-\frac{2M}{\sqrt\pi\ell}e^{-r^2/\ell^2}.
\end{equation}
Although $G_2$ tends to zero and $G_4$ has a finite on-shell limit, $X^2F_4\sim nM e^{-r^2/\ell^2}/(\sqrt\pi\ell)$. The divergent terms cancel in the combination $2XG_{4X}-G_4+4X^2F_4=-1$. Thus the well-defined geometric limit of this sequence of theories does not by itself establish the existence of a well-defined off-shell limiting action. We restrict our thermodynamic derivation to finite $n$.

\bibliography{Refs}

\providecommand{\href}[2]{#2}\begingroup\raggedright\begin{thebibliography}{10}

\bibitem{Penrose:1965}
R.~Penrose, ``Gravitational collapse and space-time singularities,''
  \href{http://dx.doi.org/10.1103/PhysRevLett.14.57}{{\em Phys. Rev. Lett.}
  {\bfseries 14} (1965) 57--59}.

\bibitem{HawkingPenrose:1970}
S.~W. Hawking and R.~Penrose, ``The singularities of gravitational collapse and
  cosmology,'' \href{http://dx.doi.org/10.1098/rspa.1970.0021}{{\em Proc. Roy.
  Soc. Lond. A} {\bfseries 314} (1970) 529--548}.

\bibitem{Bardeen}
J.~{Bardeen}, ``{Non-singular general relativistic gravitational collapse},''
  in {\em Proceedings of the 5th International Conference on Gravitation and
  the Theory of Relativity}, p.~87.
\newblock Sept., 1968.

\bibitem{Dymnikova:1992ux}
I.~Dymnikova, ``Vacuum nonsingular black hole,''
  \href{http://dx.doi.org/10.1007/BF00760226}{{\em Gen. Rel. Grav.} {\bfseries
  24} (1992) 235--242}.

\bibitem{Hayward:2005gi}
S.~A. Hayward, ``Formation and evaporation of regular black holes,''
  \href{http://dx.doi.org/10.1103/PhysRevLett.96.031103}{{\em Phys. Rev. Lett.}
  {\bfseries 96} (2006) 031103},
  \href{http://arxiv.org/abs/gr-qc/0506126}{{\ttfamily arXiv:gr-qc/0506126}}.

\bibitem{Lan:2023cvz}
C.~Lan, H.~Yang, Y.~Guo, and Y.-G. Miao, ``{Regular Black Holes: A Short Topic
  Review},'' \href{http://dx.doi.org/10.1007/s10773-023-05454-1}{{\em Int. J.
  Theor. Phys.} {\bfseries 62} no.~9, (2023) 202},
  \href{http://arxiv.org/abs/2303.11696}{{\ttfamily arXiv:2303.11696 [gr-qc]}}.

\bibitem{CarballoRubio:2021inner}
R.~Carballo-Rubio, F.~Di~Filippo, S.~Liberati, C.~Pacilio, and M.~Visser,
  ``Inner horizon instability and the unstable cores of regular black holes,''
  \href{http://dx.doi.org/10.1007/JHEP05(2021)132}{{\em JHEP} {\bfseries 05}
  (2021) 132}, \href{http://arxiv.org/abs/2101.05006}{{\ttfamily
  arXiv:2101.05006 [gr-qc]}}.

\bibitem{CarballoRubio:2022inner}
R.~Carballo-Rubio, F.~Di~Filippo, S.~Liberati, C.~Pacilio, and M.~Visser,
  ``Regular black holes without mass inflation instability,''
  \href{http://dx.doi.org/10.1007/JHEP09(2022)118}{{\em JHEP} {\bfseries 09}
  (2022) 118}, \href{http://arxiv.org/abs/2205.13556}{{\ttfamily
  arXiv:2205.13556 [gr-qc]}}.

\bibitem{AyonBeato:1998regular}
E.~Ay{\'o}n-Beato and A.~Garc{\'i}a, ``Regular black hole in general relativity
  coupled to nonlinear electrodynamics,''
  \href{http://dx.doi.org/10.1103/PhysRevLett.80.5056}{{\em Phys. Rev. Lett.}
  {\bfseries 80} (1998) 5056--5059},
  \href{http://arxiv.org/abs/gr-qc/9911046}{{\ttfamily arXiv:gr-qc/9911046}}.

\bibitem{Ayon-Beato:2000mjt}
E.~Ayon-Beato and A.~Garcia, ``{The Bardeen model as a nonlinear magnetic
  monopole},'' \href{http://dx.doi.org/10.1016/S0370-2693(00)01125-4}{{\em
  Phys. Lett. B} {\bfseries 493} (2000) 149--152},
  \href{http://arxiv.org/abs/gr-qc/0009077}{{\ttfamily arXiv:gr-qc/0009077}}.

\bibitem{Dymnikova:2004electric}
I.~Dymnikova, ``Regular electrically charged vacuum structures with de sitter
  centre in nonlinear electrodynamics coupled to general relativity,''
  \href{http://dx.doi.org/10.1088/0264-9381/21/18/009}{{\em Class. Quant.
  Grav.} {\bfseries 21} (2004) 4417--4428},
  \href{http://arxiv.org/abs/gr-qc/0407072}{{\ttfamily arXiv:gr-qc/0407072}}.

\bibitem{FanWang:2016regular}
Z.-Y. Fan and X.~Wang, ``Construction of regular black holes in general
  relativity,'' \href{http://dx.doi.org/10.1103/PhysRevD.94.124027}{{\em Phys.
  Rev. D} {\bfseries 94} (2016) 124027},
  \href{http://arxiv.org/abs/1610.02636}{{\ttfamily arXiv:1610.02636 [gr-qc]}}.

\bibitem{Nicolini:2005vd}
P.~Nicolini, A.~Smailagic, and E.~Spallucci, ``Noncommutative geometry inspired
  schwarzschild black hole,''
  \href{http://dx.doi.org/10.1016/j.physletb.2005.11.004}{{\em Phys. Lett. B}
  {\bfseries 632} (2006) 547--551},
  \href{http://arxiv.org/abs/gr-qc/0510112}{{\ttfamily arXiv:gr-qc/0510112}}.

\bibitem{Lorentzian:2022}
J.~A.~V. Campos, M.~A. Anacleto, F.~A. Brito, and E.~Passos, ``Quasinormal
  modes and shadow of noncommutative black hole,''
  \href{http://dx.doi.org/10.1038/s41598-022-12343-w}{{\em Sci. Rep.}
  {\bfseries 12} (2022) 8516},
  \href{http://arxiv.org/abs/2103.10659}{{\ttfamily arXiv:2103.10659
  [hep-th]}}.

\bibitem{Batic:2022zhao}
D.~Batic, J.~Mojahed~Faraji, and M.~Nowakowski, ``Possible connection between
  dark matter and supermassive black holes,''
  \href{http://dx.doi.org/10.1140/epjc/s10052-022-10731-0}{{\em Eur. Phys. J.
  C} {\bfseries 82} (2022) 759},
  \href{http://arxiv.org/abs/2209.02330}{{\ttfamily arXiv:2209.02330 [gr-qc]}}.

\bibitem{Konoplya:2025dm}
R.~A. Konoplya and A.~Zhidenko, ``Dark matter halo as a source of regular
  black-hole geometries,'' \href{http://dx.doi.org/10.1103/7ptp-9j1t}{{\em
  Phys. Rev. D} {\bfseries 113} (2026) 043011},
  \href{http://arxiv.org/abs/2511.03066}{{\ttfamily arXiv:2511.03066 [gr-qc]}}.

\bibitem{Bueno:2024dgm}
P.~Bueno, P.~A. Cano, and R.~A. Hennigar, ``{Regular black holes from pure
  gravity},'' \href{http://dx.doi.org/10.1016/j.physletb.2025.139260}{{\em
  Phys. Lett. B} {\bfseries 861} (2025) 139260},
  \href{http://arxiv.org/abs/2403.04827}{{\ttfamily arXiv:2403.04827 [gr-qc]}}.

\bibitem{Baake:2021regular}
O.~Baake, C.~Charmousis, M.~Hassaine, and M.~San~Juan, ``Regular black holes
  and gravitational particle-like solutions in generic dhost theories,''
  \href{http://dx.doi.org/10.1088/1475-7516/2021/06/021}{{\em JCAP} {\bfseries
  06} (2021) 021}, \href{http://arxiv.org/abs/2104.08221}{{\ttfamily
  arXiv:2104.08221 [hep-th]}}.

\bibitem{Charmousis:2025proca}
C.~Charmousis, P.~G.~S. Fernandes, and M.~Hassaine, ``Proca theory of
  four-dimensional regularized gauss-bonnet gravity and black holes with
  primary hair,'' \href{http://dx.doi.org/10.1103/9f2w-3kly}{{\em Phys. Rev. D}
  {\bfseries 111} (2025) 124008},
  \href{http://arxiv.org/abs/2504.13084}{{\ttfamily arXiv:2504.13084 [gr-qc]}}.

\bibitem{Fernandes:2025proca}
P.~G.~S. Fernandes, J.~Gou, L.~Heisenberg, and N.~Nussbaumer, ``Inflation,
  black holes with primary hair, and regular planar black holes from an
  infinite tower of regularized lovelock-proca corrections,''
  \href{http://dx.doi.org/10.1088/1475-7516/2026/04/078}{{\em JCAP} {\bfseries
  04} (2026) 078}, \href{http://arxiv.org/abs/2511.22798}{{\ttfamily
  arXiv:2511.22798 [gr-qc]}}.

\bibitem{Bahamonde:2026hedgehog}
S.~Bahamonde, ``Geometrically regular black holes with hedgehog scalar hair,''
  \href{http://dx.doi.org/10.1103/tl59-my4v}{{\em Phys. Rev. D} {\bfseries 114}
  (2026) 024016}, \href{http://arxiv.org/abs/2604.15758}{{\ttfamily
  arXiv:2604.15758 [gr-qc]}}.

\bibitem{Bronnikov:2005gm}
K.~A. Bronnikov and J.~C. Fabris, ``{Regular phantom black holes},''
  \href{http://dx.doi.org/10.1103/PhysRevLett.96.251101}{{\em Phys. Rev. Lett.}
  {\bfseries 96} (2006) 251101},
  \href{http://arxiv.org/abs/gr-qc/0511109}{{\ttfamily arXiv:gr-qc/0511109}}.

\bibitem{Karakasis:2023hni}
T.~Karakasis, N.~E. Mavromatos, and E.~Papantonopoulos, ``{Regular compact
  objects with scalar hair},''
  \href{http://dx.doi.org/10.1103/PhysRevD.108.024001}{{\em Phys. Rev. D}
  {\bfseries 108} no.~2, (2023) 024001},
  \href{http://arxiv.org/abs/2305.00058}{{\ttfamily arXiv:2305.00058 [gr-qc]}}.

\bibitem{Horndeski:1974wa}
G.~W. Horndeski, ``{Second-order scalar-tensor field equations in a
  four-dimensional space},'' \href{http://dx.doi.org/10.1007/BF01807638}{{\em
  Int. J. Theor. Phys.} {\bfseries 10} (1974) 363--384}.

\bibitem{Gleyzes:2014dya}
J.~Gleyzes, D.~Langlois, F.~Piazza, and F.~Vernizzi, ``{Healthy theories beyond
  Horndeski},'' \href{http://dx.doi.org/10.1103/PhysRevLett.114.211101}{{\em
  Phys. Rev. Lett.} {\bfseries 114} no.~21, (2015) 211101},
  \href{http://arxiv.org/abs/1404.6495}{{\ttfamily arXiv:1404.6495 [hep-th]}}.

\bibitem{Langlois:2015cwa}
D.~Langlois and K.~Noui, ``Degenerate higher derivative theories beyond
  horndeski: evading the ostrogradsky instability,''
  \href{http://dx.doi.org/10.1088/1475-7516/2016/02/034}{{\em JCAP} {\bfseries
  02} (2016) 034}, \href{http://arxiv.org/abs/1510.06930}{{\ttfamily
  arXiv:1510.06930 [gr-qc]}}.

\bibitem{Kobayashi:2019review}
T.~Kobayashi, ``Horndeski theory and beyond: a review,''
  \href{http://dx.doi.org/10.1088/1361-6633/ab2429}{{\em Rept. Prog. Phys.}
  {\bfseries 82} (2019) 086901},
  \href{http://arxiv.org/abs/1901.07183}{{\ttfamily arXiv:1901.07183 [gr-qc]}}.

\bibitem{Hui:2012nohair}
L.~Hui and A.~Nicolis, ``No-hair theorem for the galileon,''
  \href{http://dx.doi.org/10.1103/PhysRevLett.110.241104}{{\em Phys. Rev.
  Lett.} {\bfseries 110} (2013) 241104},
  \href{http://arxiv.org/abs/1202.1296}{{\ttfamily arXiv:1202.1296 [hep-th]}}.

\bibitem{Babichev:2013cya}
E.~Babichev and C.~Charmousis, ``Dressing a black hole with a time-dependent
  galileon,'' \href{http://dx.doi.org/10.1007/JHEP08(2014)106}{{\em JHEP}
  {\bfseries 08} (2014) 106}, \href{http://arxiv.org/abs/1312.3204}{{\ttfamily
  arXiv:1312.3204 [gr-qc]}}.

\bibitem{Bakopoulos:2023fmv}
A.~Bakopoulos, C.~Charmousis, P.~Kanti, N.~Lecoeur, and T.~Nakas, ``Black holes
  with primary scalar hair,''
  \href{http://dx.doi.org/10.1103/PhysRevD.109.024032}{{\em Phys. Rev. D}
  {\bfseries 109} (2024) 024032},
  \href{http://arxiv.org/abs/2310.11919}{{\ttfamily arXiv:2310.11919 [gr-qc]}}.

\bibitem{Baake:2023zsq}
O.~Baake, A.~Cisterna, M.~Hassaine, and U.~Hernandez-Vera, ``Endowing black
  holes with beyond-horndeski primary hair: An exact solution framework for
  scalarizing in every dimension,''
  \href{http://dx.doi.org/10.1103/PhysRevD.109.064024}{{\em Phys. Rev. D}
  {\bfseries 109} (2024) 064024},
  \href{http://arxiv.org/abs/2312.05207}{{\ttfamily arXiv:2312.05207
  [hep-th]}}.

\bibitem{Bakopoulos:2023sdm}
A.~Bakopoulos, N.~Chatzifotis, and T.~Nakas, ``{Compact objects with primary
  hair in shift and parity symmetric beyond Horndeski gravities},''
  \href{http://dx.doi.org/10.1103/PhysRevD.110.024044}{{\em Phys. Rev. D}
  {\bfseries 110} no.~2, (2024) 024044},
  \href{http://arxiv.org/abs/2312.17198}{{\ttfamily arXiv:2312.17198 [gr-qc]}}.

\bibitem{Bakopoulos:2025filters}
A.~Bakopoulos, C.~Charmousis, N.~Chatzifotis, and T.~Nakas, ``Theoretical
  filters for shift-symmetric horndeski gravities,''
  \href{http://dx.doi.org/10.1103/ff4t-dfy4}{{\em Phys. Rev. D} {\bfseries 113}
  (2026) 024035}, \href{http://arxiv.org/abs/2510.09547}{{\ttfamily
  arXiv:2510.09547 [gr-qc]}}.

\bibitem{Charmousis:2025axial}
C.~Charmousis, S.~Iteanu, D.~Langlois, and K.~Noui, ``Axial perturbations of
  black holes with primary scalar hair,''
  \href{http://dx.doi.org/10.1088/1475-7516/2025/05/102}{{\em JCAP} {\bfseries
  05} (2025) 102}, \href{http://arxiv.org/abs/2503.22348}{{\ttfamily
  arXiv:2503.22348 [gr-qc]}}.

\bibitem{Bahamonde:2026nonreciprocal}
S.~Bahamonde, T.~Nakas, and S.~Iteanu, ``Nonreciprocal black holes with primary
  hair in beyond horndeski gravity: Exact solutions and stability,''
  \href{http://arxiv.org/abs/2610.11712}{{\ttfamily arXiv:2610.11712 [gr-qc]}}.

\bibitem{Bekenstein:1973}
J.~D. Bekenstein, ``Black holes and entropy,''
  \href{http://dx.doi.org/10.1103/PhysRevD.7.2333}{{\em Phys. Rev. D}
  {\bfseries 7} (1973) 2333--2346}.

\bibitem{Hawking:1975}
S.~W. Hawking, ``Particle creation by black holes,''
  \href{http://dx.doi.org/10.1007/BF02345020}{{\em Commun. Math. Phys.}
  {\bfseries 43} (1975) 199--220}.

\bibitem{Ma:2014firstlaw}
M.-S. Ma and R.~Zhao, ``Corrected form of the first law of thermodynamics for
  regular black holes,''
  \href{http://dx.doi.org/10.1088/0264-9381/31/24/245014}{{\em Class. Quant.
  Grav.} {\bfseries 31} (2014) 245014},
  \href{http://arxiv.org/abs/1411.0833}{{\ttfamily arXiv:1411.0833 [gr-qc]}}.

\bibitem{Murk:2023firstlaw}
S.~Murk and I.~Soranidis, ``Regular black holes and the first law of black hole
  mechanics,'' \href{http://dx.doi.org/10.1103/PhysRevD.108.044002}{{\em Phys.
  Rev. D} {\bfseries 108} (2023) 044002},
  \href{http://arxiv.org/abs/2304.05421}{{\ttfamily arXiv:2304.05421 [gr-qc]}}.

\bibitem{Simovic:2023thermo}
F.~Simovic and I.~Soranidis, ``Euclidean and hamiltonian thermodynamics for
  regular black holes,''
  \href{http://dx.doi.org/10.1103/PhysRevD.109.044029}{{\em Phys. Rev. D}
  {\bfseries 109} (2024) 044029},
  \href{http://arxiv.org/abs/2309.09439}{{\ttfamily arXiv:2309.09439 [gr-qc]}}.

\bibitem{Toshmatov:2026firstlaw}
B.~Toshmatov, B.~Ahmedov, N.~Isamadinova, and C.~Yuan, ``Regular black holes do
  not violate the first law of thermodynamics,''
  \href{http://arxiv.org/abs/2610.08099}{{\ttfamily arXiv:2610.08099 [gr-qc]}}.

\bibitem{Bakopoulos:2024ogt}
A.~Bakopoulos, N.~Chatzifotis, and T.~Karakasis, ``{Thermodynamics of black
  holes featuring primary scalar hair},''
  \href{http://dx.doi.org/10.1103/PhysRevD.110.L101502}{{\em Phys. Rev. D}
  {\bfseries 110} no.~10, (2024) L101502},
  \href{http://arxiv.org/abs/2404.07522}{{\ttfamily arXiv:2404.07522
  [hep-th]}}.

\bibitem{Myung:2025smarr}
Y.~S. Myung and T.~Nakas, ``Smarr formula for black holes with primary and
  secondary scalar hair,'' \href{http://dx.doi.org/10.1103/qv3n-r8q9}{{\em
  Phys. Rev. D} {\bfseries 112} (2025) 064002},
  \href{http://arxiv.org/abs/2505.02368}{{\ttfamily arXiv:2505.02368 [gr-qc]}}.

\bibitem{Gibbons:1976ue}
G.~W. Gibbons and S.~W. Hawking, ``{Action Integrals and Partition Functions in
  Quantum Gravity},'' \href{http://dx.doi.org/10.1103/PhysRevD.15.2752}{{\em
  Phys. Rev. D} {\bfseries 15} (1977) 2752--2756}.

\bibitem{Bakopoulos:2024hah}
A.~Bakopoulos, T.~Karakasis, N.~E. Mavromatos, T.~Nakas, and
  E.~Papantonopoulos, ``{Exact black holes in string-inspired Euler-Heisenberg
  theory},'' \href{http://dx.doi.org/10.1103/PhysRevD.110.024014}{{\em Phys.
  Rev. D} {\bfseries 110} no.~2, (2024) 024014},
  \href{http://arxiv.org/abs/2402.12459}{{\ttfamily arXiv:2402.12459
  [hep-th]}}.

\bibitem{Bakopoulos:2024zke}
A.~Bakopoulos, T.~Karakasis, and E.~Papantonopoulos, ``{Thermodynamics of
  stealth black holes},''
  \href{http://dx.doi.org/10.1103/PhysRevD.111.024065}{{\em Phys. Rev. D}
  {\bfseries 111} no.~2, (2025) 024065},
  \href{http://arxiv.org/abs/2410.14451}{{\ttfamily arXiv:2410.14451
  [hep-th]}}.

\bibitem{Bakopoulos:2025eps}
A.~Bakopoulos and T.~Karakasis, ``{Thermodynamic analysis of shift-symmetric
  black-hole spacetimes in Horndeski gravity},''
  \href{http://dx.doi.org/10.1103/1ysn-q2k8}{{\em Phys. Rev. D} {\bfseries 112}
  no.~10, (2025) 104027}, \href{http://arxiv.org/abs/2502.07919}{{\ttfamily
  arXiv:2502.07919 [gr-qc]}}.

\bibitem{Zhao:1996}
H.~Zhao, ``Analytical models for galactic nuclei,''
  \href{http://dx.doi.org/10.1093/mnras/278.2.488}{{\em Mon. Not. Roy. Astron.
  Soc.} {\bfseries 278} (1996) 488--496},
  \href{http://arxiv.org/abs/astro-ph/9509122}{{\ttfamily
  arXiv:astro-ph/9509122}}.

\bibitem{Sebastiani:2022regular}
L.~Sebastiani and S.~Zerbini, ``Some remarks on non-singular spherically
  symmetric space-times,''
  \href{http://dx.doi.org/10.3390/astronomy1020010}{{\em Astronomy} {\bfseries
  1} (2022) 99--125}, \href{http://arxiv.org/abs/2206.03814}{{\ttfamily
  arXiv:2206.03814 [gr-qc]}}.

\bibitem{Wang:2026regular}
Z.-L. Wang and E.~Battista, ``Families of regular spacetimes and energy
  conditions,'' \href{http://dx.doi.org/10.1103/ztky-t131}{{\em Phys. Rev. D}
  {\bfseries 114} (2026) 104006},
  \href{http://arxiv.org/abs/2605.03428}{{\ttfamily arXiv:2605.03428 [gr-qc]}}.

\bibitem{Martinez:2004nb}
C.~Martinez, R.~Troncoso, and J.~Zanelli, ``{Exact black hole solution with a
  minimally coupled scalar field},''
  \href{http://dx.doi.org/10.1103/PhysRevD.70.084035}{{\em Phys. Rev. D}
  {\bfseries 70} (2004) 084035},
  \href{http://arxiv.org/abs/hep-th/0406111}{{\ttfamily arXiv:hep-th/0406111}}.

\bibitem{Myung:2007cooling}
Y.~S. Myung, Y.-W. Kim, and Y.-J. Park, ``Quantum cooling evaporation process
  in regular black holes,''
  \href{http://dx.doi.org/10.1016/j.physletb.2007.09.056}{{\em Phys. Lett. B}
  {\bfseries 656} (2007) 221--225},
  \href{http://arxiv.org/abs/gr-qc/0702145}{{\ttfamily arXiv:gr-qc/0702145}}.

\end{thebibliography}\endgroup
\bibliographystyle{utphys}
\end{document}